\documentclass[12pt]{article}
\usepackage[letterpaper,margin=1.25in]{geometry}
\usepackage{setspace}
\usepackage[T1]{fontenc}
\usepackage{lmodern,amsmath,amssymb,amsthm,mathtools,microtype}
\usepackage{enumitem,natbib}
\usepackage[colorlinks=true,linkcolor=blue,citecolor=blue,urlcolor=blue]{hyperref}
\hypersetup{pdftitle={Simplicity, Efficiency, and Equal Treatment in Random Assignment},
  pdfauthor={Masaki Miyashita, Yuta Nakamura, Noriaki Okamoto}}
\usepackage{etoolbox}
\ifdefined\AddToHook
  \AddToHook{cmd/@makefntext/before}{\setstretch{1.35}}
\else
  \makeatletter
  \pretocmd{\@makefntext}{\setstretch{1.35}}{}{}
  \makeatother
\fi
\setlist{itemsep=3pt,topsep=5pt}
\newtheorem{theorem}{Theorem}
\newtheorem{lemma}{Lemma}
\newtheorem{proposition}{Proposition}
\theoremstyle{definition}
\newtheorem{definition}{Definition}
\newtheorem{example}{Example}
\newcommand{\RP}{\operatorname{RP}}
\newcommand{\topof}[2]{\operatorname{top}_{#1}(#2)}
\newcommand{\ind}{\mathbf 1}
\newcommand{\M}{\mathcal M}
\newcommand{\R}{\mathcal R}
\newcommand{\cP}{\mathcal P}
\newcommand{\cT}{\mathcal T}
\newcommand{\bS}{\mathbf S}
\newcommand{\pass}{^{+}}
\title{Simplicity, Efficiency, and Equal Treatment\\in Random Assignment\thanks{We thank Ryoga Doi for helpful comments. Nakamura acknowledges financial support from JSPS KAKENHI Grant Number JP24K16334, and Okamoto acknowledges financial support from JSPS KAKENHI Grant Number JP24K16338.}}
\author{Masaki Miyashita\thanks{HKU Business School, The University of Hong Kong, Hong Kong; \href{mailto:masaki11@hku.hk}{masaki11@hku.hk}.}
\and Yuta Nakamura\thanks{School of Economics and Business Administration, Yokohama City University, Yokohama 236-0027, Japan; \href{mailto:y_naka@yokohama-cu.ac.jp}{y\_naka@yokohama-cu.ac.jp}.}
\and Noriaki Okamoto\thanks{Department of Economics, Meiji Gakuin University, Tokyo 108-8636, Japan; \href{mailto:nokamoto@eco.meijigakuin.ac.jp}{nokamoto@eco.meijigakuin.ac.jp}.}}
\date{\today}
\newsavebox{\frontmatterbox}
\makeatletter
\newcommand{\compacttitle}{%
  \begingroup
  \renewcommand{\thanks}[1]{\footnote{\raggedright##1}}
  \renewcommand{\and}{\hspace{1em}}
  \centering
  {\fontsize{14}{17}\selectfont\bfseries\@title\par}%
  \ifx\@author\@empty\else
    \vspace{4pt}%
    {\normalsize\@author\par}%
  \fi
  \vspace{4pt}%
  {\normalsize\@date\par}%
  \endgroup
  \vspace{6pt}%
}
\makeatother
\begin{document}
\begin{lrbox}{\frontmatterbox}
\begin{minipage}{\textwidth}
\renewcommand{\thempfootnote}{\fnsymbol{mpfootnote}}
\compacttitle
{\centering\bfseries Abstract\par}
\smallskip
\noindent
We study the assignment of indivisible objects under strict preferences.
Under \emph{pairwise efficiency}, no two agents prefer each other's
objects at any profile. With as many objects as agents, we show that
\emph{pairwise efficiency} implies \emph{Pareto efficiency} for
deterministic \emph{obviously strategy-proof} (\emph{OSP}) rules.
With surplus objects, we also assume \emph{non-wastefulness}.
Both implications hold ex post for random \emph{OSP} rules.
\emph{Lottery equal treatment of equals} (\emph{lottery ETE}) requires that exchanging
the objects of two agents with identical preferences leave the probability
of each complete allocation unchanged. \emph{Lottery ETE} is stronger than the usual
\emph{equal treatment of equals} (\emph{marginal ETE}), which concerns individual assignment
probabilities, and weaker than \emph{symmetry}. We show that
\emph{OSP}, \emph{lottery ETE}, and \emph{ex post Pareto efficiency}
characterize Random Priority. When there are as many objects as agents,
we can replace \emph{ex post Pareto efficiency} by \emph{ex post
pairwise efficiency}.
\end{minipage}
\end{lrbox}
\ifdim\dimexpr\ht\frontmatterbox+\dp\frontmatterbox+\topskip\relax>\textheight
  \PackageError{title-layout}{Title page height \the\dimexpr\ht\frontmatterbox+\dp\frontmatterbox+\topskip\relax\space exceeds \the\textheight}%
    {Shorten the front matter or reduce title spacing.}%
\fi
\noindent\usebox{\frontmatterbox}\par
\clearpage

\section{Introduction}

\citet{BM2001} study efficiency and fairness in the random assignment
of indivisible objects when agents have strict preferences over them.
Random Priority (RP) selects an order of the agents uniformly
at random. In that order, each agent chooses their favorite remaining
object. With three agents and three objects, \citet{BM2001} show that
\emph{ex post Pareto efficiency}, \emph{stochastic-dominance strategy-proofness}, and
\emph{marginal equal treatment of equals} characterize RP's individual
assignment probabilities. By strengthening the incentive and fairness
axioms, \citet{PT2026} characterize the complete RP lottery for any
number of agents. They retain \emph{ex post Pareto efficiency} and require
\emph{symmetry} and \emph{obvious strategy-proofness} (\emph{OSP}, \citealp{Li2017}). In this
paper, we weaken the efficiency and fairness axioms
in their characterization while retaining \emph{OSP}.

We first consider efficiency. An allocation is \emph{pairwise efficient} if
no two agents prefer each other's objects to their own
\citep{Ekici2024}. We show that in a balanced market, \emph{pairwise
efficiency} implies \emph{Pareto efficiency} for deterministic \emph{OSP}
rules (Theorem~\ref{thm:osp-pairwise}).\footnote{A market is balanced if
it has as many objects as agents.}
The implication also holds ex post for random \emph{OSP} rules.
When there are more objects than agents, an \emph{OSP} rule is \emph{ex
post Pareto efficient} if and only if it is \emph{ex post pairwise efficient}
and \emph{ex post non-wasteful} (Proposition~\ref{prop:surplus}).

We next consider fairness. Under \emph{symmetry}, the probability of a
complete allocation stays the same if we switch two agents' names in
both the profile and the allocation. \emph{Marginal equal treatment of
equals} (\emph{marginal ETE}) requires agents with identical preferences to
have the same probability of receiving each object.\footnote{This
property is usually called \emph{equal treatment of equals} \citep{BM2001}.
We use the name \emph{marginal ETE} to distinguish this property from \emph{lottery ETE}.}
Replacing \emph{symmetry}
by \emph{marginal ETE} in the characterization of \citet{PT2026} allows
rules other than RP \citep[see also][]{PT2023RP}. We require \emph{lottery
equal treatment of equals} (\emph{lottery ETE})\@. At any profile, exchanging the
objects of two agents with identical preferences must leave the
probability of each complete allocation unchanged. \emph{Symmetry} implies
\emph{lottery ETE}\@. \emph{Lottery ETE} is stronger
than \emph{marginal ETE}\@. We show that in a balanced market, RP is the
only \emph{OSP} rule satisfying \emph{ex post pairwise efficiency}
and \emph{lottery ETE} (Theorem~\ref{thm:main}). When there are more objects
than agents, \emph{OSP}, \emph{ex post Pareto efficiency}, and \emph{lottery ETE}
characterize RP\@.

In proving Theorem~\ref{thm:main}, we use Lemma~\ref{lem:partial-diff}
for nonempty groups of agents. Take two agents, specify a different object
for each, and hold the other agents' reports fixed.
Each of the two agents may swap two adjacent objects other than the
specified object. Consider the probability that both agents receive
their specified objects. Under \emph{OSP}, the change from the original
profile when both agents swap equals the sum of the changes when each agent swaps alone.

\subsection{Related literature}\label{sec:related-literature}

\citet{DK2026} show that \emph{pairwise efficiency} and \emph{non-wastefulness}
imply \emph{Pareto efficiency} for deterministic rules satisfying
\emph{pairwise strategy-proofness}. For deterministic rules, \emph{pairwise
strategy-proofness} is equivalent to \emph{strategy-proofness} and
\emph{non-bossiness}. A rule is \emph{non-bossy} if an agent who keeps the
same object after changing reports cannot change anyone else's assignment.
The authors ask whether \emph{strategy-proofness} suffices without \emph{non-bossiness}. For distinct objects and one object per agent, we prove \emph{Pareto efficiency} for deterministic \emph{OSP} rules satisfying
\emph{pairwise efficiency} and \emph{non-wastefulness}, including bossy rules
(Theorem~\ref{thm:osp-pairwise} and Proposition~\ref{prop:surplus}). In a balanced market, \citet[Corollary~2]{DK2026} show that RP is the
only rule satisfying \emph{probabilistic monotonicity}, \emph{ex post
pairwise efficiency}, and \emph{lottery ETE}. In
Theorem~\ref{thm:main}, we replace \emph{probabilistic monotonicity}
with \emph{OSP}.

By Theorem~\ref{thm:osp-pairwise}, the implementation characterization of \citet[Theorem~7.2]{BG2017} holds in balanced markets with \emph{pairwise efficiency} in place of \emph{Pareto efficiency}. In house reallocation, where the agents initially own distinct objects,
\citet{Ekici2024} shows that only one rule is \emph{strategy-proof} and
\emph{pairwise efficient} and gives each agent an object weakly preferred
to that agent's initial object.

In balanced markets with at least five agents, \citet{BE2025} construct
rules that satisfy \emph{ex post Pareto efficiency}, \emph{stochastic-dominance
strategy-proofness}, and \emph{marginal ETE}\@.
The individual assignment probabilities of
these rules differ from those of RP\@. \citet{BZ2026} determine the
market sizes for which these three properties characterize RP's
individual assignment probabilities.

\citet{Basteck2025} characterizes RP by \emph{ex post Pareto
efficiency}, \emph{lottery ETE}, and \emph{pairwise responsiveness}. A rule is \emph{pairwise
responsive} if, when an agent swaps two adjacent objects in a report,
the probability of each allocation assigning that agent neither object
stays the same. A \emph{Pareto efficient} \emph{OSP} rule can violate \emph{pairwise responsiveness}
(Section~\ref{sec:results}). We apply Basteck's theorem to
differences of probabilities in the market for the remaining objects.

\section{Assignment, fairness, and incentives}\label{sec:model}

Let $N$ be a set of $n\geq1$ agents and $X$ a set of $m\geq n$
distinct objects. When $m>n$, the market has \emph{surplus objects}.
We assign one object to each agent
without transfers.

Let $\cP$ be the set of all strict preferences over $X$. Each agent
$i\in N$ has preferences in $\cP$ and may \emph{report} any $R_i\in\cP$.
A \emph{profile} is a list $R=(R_i)_{i\in N}$ of reports.
We call the set $\R=\cP^N$ of all profiles the \emph{full strict domain}.
For $x,y\in X$, we write $x\succ_{R_i}y$ if $R_i$ ranks $x$ above $y$.
We write $x\succeq_{R_i}y$ if $x=y$ or $x\succ_{R_i}y$.
For $K\subseteq N$ and $i\in N$, let $R_K=(R_j)_{j\in K}$ and
$R_{-i}=(R_j)_{j\ne i}$.
For any nonempty $S\subseteq X$, we write $\topof{R_i}{S}$ for
agent $i$'s \emph{favorite} object in $S$ under $R_i$.

A \emph{complete allocation}, or \emph{allocation}, is an injection
$\mu:N\to X$. Let $\M$ be the set of all allocations. When $m=n$,
every $\mu\in\M$ is a bijection. For $\mu,\alpha\in\M$, agent $i$
with preferences $R_i$ prefers $\mu$ to $\alpha$ if and only if
$\mu(i)\succ_{R_i}\alpha(i)$.
For $K\subseteq N$, $\mu|_K$ is the restriction to $K$ and
$\mu(K)=\{\mu(i):i\in K\}$. A \emph{lottery} is a probability
distribution on $\M$. A \emph{deterministic rule} is a function
$f:\R\to\M$. We write $f_i(R)=f(R)(i)$. A \emph{random assignment rule}, or
\emph{random rule}, $\psi$ assigns a lottery to each profile $R$. We
identify a deterministic rule $f$ with the random rule that assigns
probability one to $f(R)$. Write $\psi_\mu(R)$ for the probability of
$\mu$ at $R$ and
\[
 p_{i,x}^{\psi}(R)=\sum_{\mu\in\M:\,\mu(i)=x}\psi_\mu(R)
\]
for agent $i$'s probability of receiving $x$, also called an individual
assignment probability or a \emph{marginal}.

An allocation $\alpha\in\M$ is a \emph{Pareto improvement} on $\mu\in\M$
at $R$ if
\[
 \alpha(i)\succeq_{R_i}\mu(i)\quad(i\in N),\qquad
 \alpha(j)\succ_{R_j}\mu(j)\quad\text{for some }j\in N.
\]
An allocation $\mu$ is \emph{Pareto efficient} at $R$ if no allocation is
a Pareto improvement on it at $R$. It is \emph{pairwise efficient} at $R$
if no distinct $i,j\in N$ satisfy
\[
 \mu(j)\succ_{R_i}\mu(i),\qquad \mu(i)\succ_{R_j}\mu(j),
\]
and \emph{non-wasteful} at $R$ if
\[
 \mu(i)\succ_{R_i}y\qquad
 (i\in N,\ y\in X\setminus\mu(N)).
\]
A deterministic rule $f$ is \emph{Pareto efficient} if $f(R)$ is \emph{Pareto
efficient} at $R$ for every $R\in\R$. A random rule $\psi$ is \emph{ex
post Pareto efficient} if, for every $R\in\R$, every $\mu$ with
$\psi_\mu(R)>0$ is \emph{Pareto efficient} at $R$. We define \emph{pairwise
efficiency} and \emph{non-wastefulness} of rules, and their ex post versions, in
the same way. Every \emph{Pareto efficient} allocation is \emph{pairwise efficient}
and \emph{non-wasteful}.

\begin{definition}
For $\mu\in\M$ and distinct $i,j\in N$, let $\mu^{ij}$ be the allocation with
\[
 \mu^{ij}(i)=\mu(j),\qquad \mu^{ij}(j)=\mu(i),\qquad
 \mu^{ij}(k)=\mu(k)\quad(k\notin\{i,j\}).
\]
A rule $\psi$ satisfies \emph{lottery equal treatment of equals (lottery ETE)} if
\begin{equation}\label{eq:ete}
 R_i=R_j\quad\Longrightarrow\quad
 \psi_\mu(R)=\psi_{\mu^{ij}}(R)\quad(\mu\in\M).
\end{equation}
It satisfies \emph{marginal ETE} if
\[
 R_i=R_j\quad\Longrightarrow\quad
 p_{i,x}^{\psi}(R)=p_{j,x}^{\psi}(R)\quad(x\in X).
\]
\end{definition}

\emph{Lottery ETE} implies \emph{marginal ETE} by summation.
A rule $\psi$ is \emph{symmetric} if, for every $R\in\R$, $\mu\in\M$,
and permutation $\pi$ of $N$,
\[
 \begin{gathered}
 \psi_{\pi\mu}(\pi R)=\psi_\mu(R),\\
 \text{where }(\pi R)_{\pi(i)}=R_i
 \quad\text{and}\quad(\pi\mu)(\pi(i))=\mu(i).
 \end{gathered}
\]
If $R_i=R_j$ and $\pi$ is the transposition of $i$ and $j$, then
$\pi R=R$ and $\pi\mu=\mu^{ij}$, so \emph{symmetry} implies \emph{lottery ETE}.

An \emph{order} is a bijection $d:\{1,\ldots,n\}\to N$, written
$d=(d_1,\ldots,d_n)$. In \emph{serial dictatorship}, the allocation
$f^d(R)$ satisfies
\[
 f^d_{d_k}(R)
 =\topof{R_{d_k}}{X\setminus\{f^d_{d_1}(R),\ldots,f^d_{d_{k-1}}(R)\}}
 \qquad(k=1,\ldots,n).
\]
Random Priority (RP) chooses each of the $n!$ orders with probability
$1/n!$. Thus
\[
 \RP_\mu(R)=\frac1{n!}\sum_d\ind\{f^d(R)=\mu\},
\]
where $\ind$ denotes the indicator.

Fix $R\in\R$, an order $d$, and an allocation $\alpha\in\M$ with
$\alpha\ne f^d(R)$. Let $k$ be the first position with
$\alpha(d_k)\ne f^d_{d_k}(R)$. For every $s<k$,
$f^d_{d_s}(R)=\alpha(d_s)\ne\alpha(d_k)$, so $\alpha(d_k)$ was available
to $d_k$. Hence $f^d_{d_k}(R)\succ_{R_{d_k}}\alpha(d_k)$.
Thus $f^d(R)$ is \emph{Pareto efficient}, and RP is \emph{ex post Pareto efficient}.

For \emph{lottery ETE}, take distinct $i,j\in N$ with $R_i=R_j$.
Exchanging their positions in $d$ gives an order $d'$ with
$f^{d'}(R)=(f^d(R))^{ij}$. Exchanging the positions again gives back
$d$. Thus $\mu$ and $\mu^{ij}$ occur in the same number of orders,
so $\RP_\mu(R)=\RP_{\mu^{ij}}(R)$ for every $\mu\in\M$.

A \emph{mechanism} is a finite extensive-form game form with perfect
recall. Its players are the agents and Nature \citep[see][]{Li2017,PT2023Simplicity}.
The \emph{outcome} at a terminal history is a complete allocation.
The \emph{mover} at a nonterminal history is the player who acts there.
The probabilities of Nature's actions do not depend on the profile.
The mechanism specifies a strategy for each $i\in N$ and $R_i\in\cP$.
We call play according to these strategies \emph{prescribed play}.
The mechanism \emph{induces} the rule $\psi$ for
which $\psi_\mu(R)$ is the probability that prescribed play at $R$ ends
with outcome $\mu$. A \emph{first departure} of a strategy of agent $i$
from the strategy prescribed for $R_i$ is an information set of $i$ that
both strategies can reach and at which they choose different actions.
Prescribed play is \emph{obviously dominant} \citep{Li2017} if, at every
first departure, agent $i$ weakly prefers under $R_i$ every outcome that
the prescribed strategy can reach from that information set to every
outcome that the other strategy can reach from it. A rule is
\emph{OSP-implementable}, or simply \emph{OSP}, if a mechanism with
\emph{obviously dominant} prescribed play induces it.

A mechanism has \emph{perfect information} if every information set
is a single history. The initial history is the \emph{root}. By
\citet[Lemma~A.4]{PT2023Simplicity}, every \emph{OSP} rule has a
perfect-information \emph{OSP} implementation in which Nature moves
only at the root, if at all. If Nature has no move, we give Nature a
single action at the root. The agents observe Nature's choice before
they act. Fixing any root action with positive probability gives a
deterministic \emph{OSP} rule.

A deterministic rule $f$ is \emph{strategy-proof} if
\begin{equation}\label{eq:deterministic-sp}
 f_i(R_i,R_{-i})\succeq_{R_i}f_i(R_i',R_{-i})
\end{equation}
for every $i\in N$, $R\in\R$, and $R_i'\in\cP$.
Every deterministic \emph{OSP} rule is \emph{strategy-proof}.
For random rules,
\emph{stochastic-dominance strategy-proofness} (\emph{SD-strategy-proofness})
means
\[
 \sum_{y:\,y\succeq_{R_i}x}p_{i,y}^{\psi}(R_i,R_{-i})
 \geq
 \sum_{y:\,y\succeq_{R_i}x}p_{i,y}^{\psi}(R_i',R_{-i})
\]
for every $i\in N$, $R\in\R$, $R_i'\in\cP$, and $x\in X$.

An action \emph{clinches} an object if the agent who takes the action
receives that object at every terminal history following that action.

\section{From pairwise to Pareto efficiency}\label{sec:efficiency}

At $(R,\mu)$, agent $i$ \emph{envies} $j$ if
$\mu(j)\succ_{R_i}\mu(i)$. An \emph{improving cycle} consists of
distinct agents $i_1,\ldots,i_k$, $k\geq2$, satisfying
\[
 \mu(i_{s+1})\succ_{R_{i_s}}\mu(i_s)\quad(s=1,\ldots,k),
 \qquad i_{k+1}=i_1.
\]

\begin{theorem}\label{thm:osp-pairwise}
Let $m=n\geq1$. On the full strict domain, every \emph{OSP-implementable}
deterministic rule that is \emph{pairwise efficient} is \emph{Pareto
efficient}.
Consequently, an \emph{OSP-implementable} random assignment rule is \emph{ex post
pairwise efficient} if and only if it is \emph{ex post Pareto efficient}.
\end{theorem}

\begin{proof}
Let $\psi$ be \emph{OSP-implementable} and \emph{ex post pairwise efficient}.
Use a perfect-information implementation of $\psi$ in which Nature moves
only at the root (Section~\ref{sec:model}). Take any root action with
positive probability and let $f$ be the resulting deterministic \emph{OSP} rule.
For every $R\in\R$, we have $\psi_{f(R)}(R)>0$, so $f$ is
\emph{pairwise efficient}. In Appendix~\ref{app:osp-pairwise}, we show
that no allocation chosen by a \emph{pairwise efficient} deterministic
\emph{OSP} rule admits an improving cycle in a balanced market.
Since any Pareto improvement in a balanced market contains an
improving cycle, $f$ is \emph{Pareto efficient}. Every allocation with positive probability
under $\psi$ at $R$ is the outcome at $R$ of one of these deterministic
rules. Hence $\psi$ is \emph{ex post Pareto efficient}. The reverse
implication follows from the definitions.
\end{proof}

The deterministic proof uses \emph{OSP} only through \emph{strategy-proofness} and
the following property of deterministic \emph{OSP} rules \citep{PT2023Simplicity}. For
every deterministic \emph{OSP} rule $f$ and all nonempty
$S_i\subseteq\cP$ $(i\in N)$ such that $\prod_{i\in N}S_i$ contains more
than one profile, there are $i\in N$ with $|S_i|\geq2$, $t\in S_i$, and
$x\in X$ such that
\[
 f_i(t,R_{-i})=x\qquad\text{for all }R_{-i}\in\prod_{j\ne i}S_j.
\]
We call this Property~(D) (Lemma~\ref{lem:pw-D}).

We use Property~(D) to construct a tree, starting with all profiles
in $\R$. At each node with more than one profile, we choose an agent
$i$ as in Property~(D). Agent $i$ either \emph{clinches} an object by
making a report $t$ that fixes $i$'s object, or \emph{passes} by
ruling out all such reports.

When an agent passes, consider the objects the agent could receive at
that node. Exclude the objects the agent could have clinched at this
or any earlier pass. If only one object remains, we say that the agent
starts to \emph{lurk} that object, following \citet{BG2017}
(Definition~\ref{def:pw-tree}). Under \emph{pairwise efficiency}, at
least one of the remaining objects is not lurked by any other agent
at the node where the agent passes (Proposition~\ref{prop:pw-nobad}).

Fix $R\in\R$ and number the nodes on the path to $\{R\}$ starting at
zero. For each $x\in X$, let $\varphi(x)$ be the index of the first node
where an agent clinches $x$ or starts to lurk $x$. In
Appendix~\ref{app:pw-acyclic}, we prove that
\[
 f_j(R)\succ_{R_i}f_i(R)
 \quad\Longrightarrow\quad
 \varphi(f_j(R))<\varphi(f_i(R)).
\]

\paragraph{Surplus objects.}
Suppose $m>n$. Serial dictatorship restricted to a fixed set of $n$
objects is \emph{OSP} and \emph{pairwise efficient}. If agent $i$ ranks
an object $y$ outside the set first, $y$ remains unassigned. Giving
$y$ to $i$ and keeping all other assignments fixed is a Pareto improvement.

\begin{proposition}\label{prop:surplus}
Let $m>n$. On the full strict domain, an \emph{OSP-implementable} deterministic
rule is \emph{Pareto efficient} if and only if it is \emph{pairwise
efficient} and \emph{non-wasteful}. Consequently, an
\emph{OSP-implementable} random assignment rule is \emph{ex post Pareto efficient} if
and only if it is \emph{ex post pairwise efficient} and \emph{ex post non-wasteful}.
\end{proposition}

\begin{proof}
By definition, every \emph{Pareto efficient} allocation is \emph{pairwise efficient} and
\emph{non-wasteful}. For the converse, let $\psi$ be an \emph{OSP}
rule that is \emph{ex post pairwise efficient} and \emph{ex post
non-wasteful}. Add $m-n$ agents with unrestricted strict preferences over $X$.
After the original agents receive their objects under an \emph{OSP}
implementation of $\psi$, the added agents choose in a fixed order.
Each added agent sees the remaining objects and keeps the object chosen.
Choosing the favorite is \emph{obviously dominant}, so the extended rule is \emph{OSP}.

Fix the added agents' reports. Take any $R\in\R$ and $\mu\in\M$ with
$\psi_\mu(R)>0$. The added agents' choices complete $\mu$ to an
allocation with probability $\psi_\mu(R)$.
By \emph{pairwise efficiency} of $\mu$, no two original agents prefer
each other's objects. By \emph{non-wastefulness} of $\mu$, each original
agent $i$ prefers $\mu(i)$ to every object left for the added agents.
An added agent could have chosen any object taken later and prefers
the chosen object. Thus the extended rule is \emph{ex post pairwise efficient}.
The market now has $m$ agents and $m$ objects, so the extended rule is
\emph{ex post Pareto efficient} by Theorem~\ref{thm:osp-pairwise}.

Suppose $\alpha\in\M$ is a Pareto improvement on $\mu$ at $R$.
By \emph{non-wastefulness} of $\mu$,
\[
 \alpha(i)\succeq_{R_i}\mu(i)\succ_{R_i}y
 \qquad(i\in N,\ y\in X\setminus\mu(N)).
\]
Hence $\alpha(N)\subseteq\mu(N)$. Give each original agent $i$ the
object $\alpha(i)$. The added agents keep their objects because all
of those objects lie outside $\mu(N)$. At least one original agent is
better off, and no agent is worse off. This contradicts \emph{Pareto
efficiency} of the extended allocation. Thus every $\mu$ with
$\psi_\mu(R)>0$ is \emph{Pareto efficient} at $R$, as required for
\emph{ex post Pareto efficiency} of $\psi$.
\end{proof}

\section{Equal treatment and Random Priority}\label{sec:results}

\begin{theorem}\label{thm:main}
Let $\psi$ be a random rule on the full strict domain. If $m=n$, then
$\psi$ satisfies \emph{OSP}, \emph{ex post pairwise efficiency}, and \emph{lottery
ETE} if and only~if
\[
 \psi_\mu(R)=\RP_\mu(R)\qquad(R\in\R,\ \mu\in\M).
\]
For every $m\geq n$, $\psi$ satisfies \emph{OSP}, \emph{ex post Pareto
efficiency}, and \emph{lottery ETE} if and only if $\psi=\RP$.
\end{theorem}

\citet{Basteck2025} shows that RP is the only random rule
that satisfies \emph{ex post Pareto efficiency}, \emph{lottery ETE}, and \emph{pairwise
responsiveness}, which is defined as follows.

\begin{definition}\label{def:pr}
Two strict preference orders $R_i,R_i'\in\cP$ \emph{differ by an adjacent swap} of
$x,y\in X$ if $R_i\ne R_i'$ and
\[
 z\succ_{R_i}w\iff z\succ_{R_i'}w
 \qquad\text{for all }z,w\in X\text{ with }\{z,w\}\ne\{x,y\}.
\]
The swap \emph{excludes} every object other than $x$ and $y$.
A rule $\psi$ is \emph{pairwise responsive} if
\[
 \psi_\mu(R_i,R_{-i})=\psi_\mu(R_i',R_{-i})
\]
for all $i\in N$, $R_{-i}$, $\mu\in\M$, and $R_i,R_i'$ that differ by an
adjacent swap excluding $\mu(i)$.
\end{definition}

An \emph{OSP} rule can violate \emph{pairwise responsiveness}. Consider
the rule for three agents and objects $a,b,c$ in \citet[Example~1]{Basteck2025}.
Agent~1 receives the object listed first in the report. If the other
two objects appear in alphabetical order in the report, agent~2 chooses
next. Otherwise agent~3 chooses next. The last agent receives the
remaining object. Suppose agents~2 and~3 prefer the same remaining
object. Swapping the last two objects in agent~1's report then exchanges
the assignments of agents~2 and~3.

\subsection{Changes in the probability of a partial allocation}

For $K\subseteq N$, an injection $\lambda:K\to X$ is a
\emph{partial allocation}. For each $i\in K$, choose two reports
$R_i^0,R_i^1\in\cP$ that differ by an adjacent swap excluding $\lambda(i)$.
For any function $g:\R\to\mathbb R$, define
\[
 \begin{gathered}
 \Delta_i g(R_{-i})=g(R_i^1,R_{-i})-g(R_i^0,R_{-i}),\\
 \Delta_K=\prod_{i\in K}\Delta_i,
 \qquad \Delta_\varnothing g=g.
 \end{gathered}
\]
The operators $\Delta_i$ commute.

\begin{lemma}\label{lem:partial-diff}
Let $\psi$ be an \emph{OSP-implementable} rule, $K\subseteq N$ a nonempty set,
and $\lambda:K\to X$ a partial allocation. Then
\[
 \Delta_K
 \sum_{\substack{\alpha\in\M\\\alpha|_K=\lambda}}
       \psi_\alpha=0
\]
for every family of pairs $(R_i^0,R_i^1)_{i\in K}$ as above and all
$R_{N\setminus K}$.
\end{lemma}

\begin{proof}
In the implementation of $\psi$ described in Section~\ref{sec:model},
fix a root action of positive probability. Let $f$ be the deterministic
\emph{OSP} rule after that action.
Take $i\in K$ and fix $R_{-i}$. Let $u=f_i(R_i^0,R_{-i})$ and
$v=f_i(R_i^1,R_{-i})$. If $u\ne v$, then by~\eqref{eq:deterministic-sp},
\[
 u\succ_{R_i^0}v,\qquad v\succ_{R_i^1}u.
\]
Only the swapped objects can satisfy both inequalities. The swap
excludes $\lambda(i)$, so
\[
 \Delta_i\ind\{f_i(R)=\lambda(i)\}=0
 \qquad\text{for every fixed }R_{-i}.
\]

This proves $\Delta_K\ind\{f(R)|_K=\lambda\}=0$ for $|K|=1$.
For the induction step, let $|K|>1$ and fix $R_{N\setminus K}$.
Apply Property~(D) (Lemma~\ref{lem:pw-D}) to
\[
 \prod_{i\in K}\{R_i^0,R_i^1\}\times\prod_{j\in N\setminus K}\{R_j\}.
\]
For some $i\in K$ and $e\in\{0,1\}$, reporting $R_i^e$ gives $i$ a
fixed object $x$ on this product. Changing only $i$'s report does not
change whether $i$ receives $\lambda(i)$, since
$\Delta_i\ind\{f_i(R)=\lambda(i)\}=0$. Thus at every profile in the product,
\[
 \ind\{f(R)|_K=\lambda\}
 =\ind\{x=\lambda(i)\}\,
  \ind\{f(R)|_{K\setminus\{i\}}=\lambda|_{K\setminus\{i\}}\}.
\]
Fix either report of $i$. The first factor is constant. By induction,
applying $\Delta_{K\setminus\{i\}}$ to the second factor gives zero.
Subtracting across the two reports of $i$ gives $\Delta_K\ind\{f(R)|_K=\lambda\}=0$.
Nature's probabilities at the root
are independent of $R$, so averaging over $f$ gives
\[
 \Delta_K\sum_{\alpha\in\M:\,\alpha|_K=\lambda}\psi_\alpha=0.
\]
\end{proof}

\subsection{Completing a partial allocation}

For the next lemma, we also allow $N=\varnothing$. Let $S\subseteq X$
satisfy $|S|\geq|N|$. The profiles range over $\R$.
The allocations $\mu$ range over the injections $N\to S$. For each $R\in\R$ and each
such $\mu$, let $H_\mu(R)\in\mathbb R$. We say that $H$ satisfies \emph{lottery
ETE} if, for all distinct $i,j\in N$,
\[
 R_i=R_j\quad\Longrightarrow\quad H_\mu(R)=H_{\mu^{ij}}(R),
\]
and \emph{pairwise responsiveness} if
\[
 H_\mu(R_i,R_{-i})=H_\mu(R_i',R_{-i})
\]
whenever $R_i,R_i'$ differ by an adjacent swap excluding $\mu(i)$.
An injection $\mu:N\to S$ is \emph{Pareto efficient} at $R$ among injections
$N\to S$ if no injection $\alpha:N\to S$ is a Pareto improvement on it
at $R$.

\begin{lemma}\label{lem:signed-pr}
Suppose $H$ satisfies \emph{lottery ETE} and \emph{pairwise responsiveness} and, for
every $R$,
\[
 \begin{gathered}
 \sum_{\mu}H_\mu(R)=0,\\
 H_\mu(R)=0
 \quad\text{if $\mu$ is not \emph{Pareto efficient} at $R$ among injections $N\to S$}.
 \end{gathered}
\]
Then $H_\mu(R)=0$ for every $R$ and $\mu$.
\end{lemma}

\begin{proof}
We induct on $|N|$, allowing every $S\subseteq X$ with $|S|\geq|N|$.
If $N=\varnothing$, the only $\mu$ is the empty injection, and
$H_\mu(R)=0$ because $\sum_\mu H_\mu(R)=0$. If $N=\{i\}$, then
$H_\mu(R)=0$ unless $\mu(i)=\topof{R_i}{S}$. Since the sum is zero,
the term for $\mu(i)=\topof{R_i}{S}$ is also zero.

Suppose $|N|\geq2$. Let $R_j^0,R_j^1$ differ by an adjacent swap of
$x\in S$ and an object of $X\setminus S$. By \emph{pairwise responsiveness},
\[
 H_\mu(R_j^1,R_{-j})-H_\mu(R_j^0,R_{-j})=0
 \qquad\text{if }\mu(j)\ne x.
\]
For each injection $\alpha:N\setminus\{j\}\to S\setminus\{x\}$, we write
$\{j\mapsto x\}\cup\alpha$ for the injection $N\to S$ that maps $j$ to
$x$ and agrees with $\alpha$ on $N\setminus\{j\}$, and we define
\[
 G_\alpha(R_{-j})
 =H_{\{j\mapsto x\}\cup\alpha}(R_j^1,R_{-j})
  -H_{\{j\mapsto x\}\cup\alpha}(R_j^0,R_{-j}).
\]
Allocations with $\mu(j)\ne x$ contribute zero to the sum over $\mu$
below. Since $\sum_\mu H_\mu(R)=0$ at both reports of $j$, we have
\[
 \sum_\alpha G_\alpha(R_{-j})
 =\sum_{\mu}
   \bigl[H_\mu(R_j^1,R_{-j})-H_\mu(R_j^0,R_{-j})\bigr]
 =0.
\]
Suppose $\alpha':N\setminus\{j\}\to S\setminus\{x\}$ is a Pareto
improvement on $\alpha$ at $R_{-j}$. Since $j$ keeps $x$,
$\{j\mapsto x\}\cup\alpha'$ improves on $\{j\mapsto x\}\cup\alpha$
at $(R_j^e,R_{-j})$ for $e=0,1$. Both terms defining $G_\alpha(R_{-j})$ are
therefore zero. For distinct $i,k\in N\setminus\{j\}$ with $R_i=R_k$, \emph{lottery ETE}
for $H$ at $R_j^0$ and $R_j^1$ implies
$G_\alpha(R_{-j})=G_{\alpha^{ik}}(R_{-j})$. An adjacent swap by
$i\ne j$ excluding $\alpha(i)$ preserves both terms of $G_\alpha$ by
\emph{pairwise responsiveness} of $H$.
By the induction hypothesis for agents $N\setminus\{j\}$ and objects
$S\setminus\{x\}$, we have $G=0$. For $\mu(j)=x$,
\[
 H_\mu(R_j^1,R_{-j})-H_\mu(R_j^0,R_{-j})
 =G_{\mu|_{N\setminus\{j\}}}(R_{-j})=0.
\]

An adjacent swap of an object in $S$ with one outside $S$ leaves
$H_\mu$ unchanged for every $\mu$. A swap of two adjacent objects
outside $S$ excludes the reporting agent's assigned object, so
\emph{pairwise responsiveness} applies. Fix an order on $X\setminus S$.
Moving the objects outside $S$ to the bottom of each report in that
order therefore leaves $H_\mu$ unchanged. Hence
\[
 R_i|_S=R_i'|_S\ \text{for every }i\in N
 \quad\Longrightarrow\quad H_\mu(R)=H_\mu(R'),
\]
where $R_i|_S$ denotes the restriction of $R_i$ to $S$.
To evaluate $H$ on $S$, append the fixed list to each report.
Identical reports have identical extensions, and adjacent objects in $S$
remain adjacent. Thus $H$ satisfies \emph{lottery ETE} and
\emph{pairwise responsiveness} on $S$.

Let $\RP$ denote Random Priority for agents $N$ and objects $S$.
Take a \emph{Pareto efficient} allocation $\mu:N\to S$ at $R$.
Every object in $S$ that agent $i$ prefers to $\mu(i)$ is assigned.
Otherwise $i$ could take a preferred unassigned object. Since $\mu$ has
no improving cycle, order the agents so that $j$ precedes $i$ whenever
$\mu(j)\succ_{R_i}\mu(i)$. If each earlier agent $j$ takes $\mu(j)$,
every object preferred by $i$ to $\mu(i)$ has already been taken.
Agent $i$ therefore chooses $\mu(i)$. Serial dictatorship in this order
gives $\mu$, so $\RP_\mu(R)\geq 1/|N|!$.

Since there are finitely many profiles and allocations, take
$\varepsilon>0$ such that
\[
 \varepsilon |H_\mu(R)|<\frac{1}{|N|!}
 \qquad\text{for every $R$ and every injection $\mu:N\to S$}.
\]
If $\mu$ is \emph{Pareto efficient} at $R$, then
\[
 \RP_\mu(R)+\varepsilon H_\mu(R)
 \geq 1/|N|!-\varepsilon |H_\mu(R)|>0.
\]
Otherwise $\RP_\mu(R)=H_\mu(R)=0$. At every $R$ the entries of
$\RP+\varepsilon H$ sum to one because $\sum_\mu H_\mu(R)=0$.
Thus $\RP+\varepsilon H$ is an
\emph{ex post Pareto efficient} rule. The equalities defining \emph{lottery ETE}
and \emph{pairwise responsiveness} hold for RP \citep[Theorem~1]{Basteck2025}
and for $H$, so they also hold for $\RP+\varepsilon H$.
Since $|S|\geq |N|$, we can apply
the same theorem to the rule $\RP+\varepsilon H$ on
the full strict domain for agents $N$ and objects $S$. We obtain
\[
 \RP_\mu(R)+\varepsilon H_\mu(R)=\RP_\mu(R),
 \qquad\text{hence }H_\mu(R)=0.
\]
Since $H_\mu(R)$ depends only on the restrictions of the reports to
$S$, we have $H=0$ for every profile of strict preferences on $X$.
\end{proof}

\begin{proof}[Proof of Theorem~\ref{thm:main}]
In Section~\ref{sec:model}, we showed that RP is \emph{ex post
Pareto efficient} and satisfies \emph{lottery ETE}\@. To implement RP,
let Nature select each order $d$ with probability $1/n!$.
In that order, each agent sees the remaining objects, chooses one, and
keeps it. Choosing the favorite remaining object is \emph{obviously
dominant}, so RP is \emph{OSP}\@.

Let $m\geq n$ and let $\psi$ satisfy \emph{OSP}, \emph{ex post Pareto
efficiency}, and \emph{lottery ETE}\@. When $m=n$, every \emph{OSP} rule
that is \emph{ex post pairwise efficient} is \emph{ex post Pareto
efficient} by Theorem~\ref{thm:osp-pairwise}.

Suppose $\psi\ne\RP$. For $K=\varnothing$, we have
$\Delta_\varnothing(\psi_\mu-\RP_\mu)(R)=\psi_\mu(R)-\RP_\mu(R)\ne0$
for some $\mu\in\M$ and $R\in\R$. Choose $K\subseteq N$ of maximum
size such that
\[
 \Delta_K(\psi_\mu-\RP_\mu)(R_{N\setminus K})\ne0
\]
for some $\mu\in\M$, $R_{N\setminus K}\in\cP^{N\setminus K}$, and
pairs $(R_i^0,R_i^1)_{i\in K}$ of reports in $\cP$. Each pair must
differ by an adjacent swap excluding $\mu(i)$. Fix $\mu$ and the
reports at which the difference is nonzero.
Let $\lambda=\mu|_K$. For each injection
$\sigma:N\setminus K\to X\setminus\lambda(K)$, we write
$\lambda\cup\sigma\in\M$ for the allocation that agrees with $\lambda$
on $K$ and with $\sigma$ on $N\setminus K$. For each profile
$Q_{N\setminus K}\in\cP^{N\setminus K}$, let
\[
 H_\sigma(Q_{N\setminus K})
 =\Delta_K(\psi_{\lambda\cup\sigma}-\RP_{\lambda\cup\sigma})(Q_{N\setminus K}).
\]
As $\sigma$ ranges over the injections $N\setminus K\to X\setminus\lambda(K)$,
$\lambda\cup\sigma$ ranges once over all $\alpha\in\M$ with $\alpha|_K=\lambda$.
Thus at every $Q_{N\setminus K}$,
\[
 \sum_\sigma H_\sigma(Q_{N\setminus K})
 =\left[\Delta_K\sum_{\substack{\alpha\in\M\\\alpha|_K=\lambda}}
              (\psi_\alpha-\RP_\alpha)\right](Q_{N\setminus K})=0.
\]
For $K\ne\varnothing$, Lemma~\ref{lem:partial-diff} gives
$\Delta_K\sum_{\alpha|_K=\lambda}\psi_\alpha=0$ and
$\Delta_K\sum_{\alpha|_K=\lambda}\RP_\alpha=0$, since $\psi$ and RP are \emph{OSP}\@.
For $K=\varnothing$, the sum is over all allocations and equals $1-1=0$.

Suppose $\sigma'$ is a Pareto improvement on $\sigma$ at $Q_{N\setminus K}$
among injections $N\setminus K\to X\setminus\lambda(K)$.
For each $i\in K$, both $\lambda\cup\sigma$ and $\lambda\cup\sigma'$ assign
$\lambda(i)$ to $i$. Thus $\lambda\cup\sigma'$ is a Pareto improvement on
$\lambda\cup\sigma$ at $(Q_K,Q_{N\setminus K})$ for every $Q_K\in\cP^K$.
By \emph{ex post Pareto efficiency},
\[
 \psi_{\lambda\cup\sigma}(Q_K,Q_{N\setminus K})
 =\RP_{\lambda\cup\sigma}(Q_K,Q_{N\setminus K})=0
 \qquad(Q_K\in\cP^K).
\]
Hence $H_\sigma(Q_{N\setminus K})=0$. Since $\psi$ and RP satisfy
\emph{lottery ETE}, for all distinct $i,j\in N\setminus K$,
\[
 Q_i=Q_j\quad\Longrightarrow\quad
 H_\sigma(Q_{N\setminus K})
   =H_{\sigma^{ij}}(Q_{N\setminus K}).
\]
Finally, consider an adjacent swap by $j\notin K$ excluding $\sigma(j)$.
Since $|K|$ is maximal,
\[
 \Delta_jH_\sigma
 =\Delta_{K\cup\{j\}}
      (\psi_{\lambda\cup\sigma}-\RP_{\lambda\cup\sigma})
 =0.
\]
By Lemma~\ref{lem:signed-pr}, $H_\sigma(Q_{N\setminus K})=0$ for
every $\sigma$ and $Q_{N\setminus K}$. In particular,
\[
 0=H_{\mu|_{N\setminus K}}(R_{N\setminus K})
   =\Delta_K(\psi_\mu-\RP_\mu)(R_{N\setminus K}),
\]
contrary to the choice of $\mu$, $K$, and the reports. Therefore $\psi=\RP$.
\end{proof}

\section{The role of the incentive and fairness assumptions}\label{sec:limits}

Both examples have four agents and four objects. In each example the
rule is \emph{ex post Pareto efficient} and differs from RP\@.
The rule in Example~\ref{ex:marginal} follows the construction of
\citet{PT2023RP}. It satisfies \emph{OSP} and \emph{marginal ETE}\@.
The rule in Example~\ref{ex:sdsp} satisfies \emph{symmetry} and
\emph{SD-strategy-proofness}.

\begin{example}\label{ex:marginal}
Let $N=\{1,2,3,4\}$ and $X=\{w,x,y,z\}$. Let $T\in\cP$ satisfy
$w\succ_Tx\succ_Ty\succ_Tz$. For an order $d$ and a
profile $R$, let
\[
 d^R=
 \begin{cases}
  (1,2,3,4),& R_1=R_2=T\text{ and }(d_1,d_2)=(1,2),\\
  (2,1,4,3),& R_1=R_2=T\text{ and }(d_1,d_2)=(2,1),\\
  d,&\text{otherwise},
 \end{cases}
\]
and define
\[
 \psi_\mu(R)=\frac1{24}\sum_d\ind\{f^{d^R}(R)=\mu\}.
\]
The mechanism selects each $d$ with probability $1/24$. Agents $d_1$
and $d_2$ report in turn. If agents~1 and~2 report first and both
report $T$, agent~3 goes next after $(1,2)$ and agent~4 goes next
after $(2,1)$. Otherwise the mechanism follows $d$. Each agent sees the
remaining objects and receives the one ranked highest in the report.
Truthful reporting is therefore \emph{obviously dominant}, so $\psi$ is
\emph{OSP}\@. Serial dictatorship in order $d^R$ gives the \emph{Pareto
efficient} allocation $f^{d^R}(R)$.

We compare the marginals of $\psi$ and RP\@.
Only the four orders starting with $(1,2)$ or $(2,1)$ need to be
checked, and only when $R_1=R_2=T$. In all other cases $d^R=d$.
In the four orders, $d_1$ takes $w$ and $d_2$ takes $x$.
Under RP, agent~3 chooses first from $\{y,z\}$ in the two orders with
$d_3=3$. Under $\psi$, agent~3 chooses first in the two orders with
$d_1=1$. Hence
\[
 p_{i,u}^{\psi}(R)=p_{i,u}^{\RP}(R)
 \qquad(i\in N,\ u\in X,\ R\in\R).
\]
At $R=(T,T,T,T)$, agents~1 and~2 receive $w$ and $x$, respectively,
only when $d$ starts with $(1,2)$. Both orders starting with $(1,2)$
give $d^R=(1,2,3,4)$. Listing the objects in agent order, we have
\[
 \psi_{(w,x,y,z)}(R)=\frac2{24}=\frac1{12},\qquad
 \psi_{(w,x,z,y)}(R)=0.
\]
Since $R_3=R_4$ and $(w,x,z,y)=(w,x,y,z)^{34}$, $\psi$ violates \emph{lottery
ETE}.
\end{example}

Even in balanced markets, it remains open whether every \emph{ex post
Pareto efficient} \emph{OSP} rule satisfying \emph{marginal ETE} gives
each agent the same individual assignment probabilities as RP.

\begin{example}
\label{ex:sdsp}
Let $N=\{1,2,3,4\}$ and $X=\{a,b,c,d\}$. Take the profile
$R=(abcd,abcd,abdc,bacd)$. The letters in a report list the objects
from best to worst. The letters in an allocation list the objects
received by agents $1,2,3,4$, in that order. At $R$, let
\[
 \psi_\mu(R)=
 \begin{cases}
  1/4,&\mu\in\{acdb,cadb\},\\
  1/6,&\mu\in\{bdac,dbac\},\\
  1/12,&\mu\in\{acbd,cabd\},\\
  0,&\text{otherwise}.
 \end{cases}
\]
For every permutation $\pi$ of $N$ and every $\mu\in\M$, set
\[
 \psi_{\pi\mu}(\pi R)=\psi_\mu(R).
\]
At every profile $Q$ other than the profiles $\pi R$, set
$\psi(Q)=\RP(Q)$. Only agents~1 and~2 have identical reports at $R$.
Exchanging their objects pairs $acdb$ with $cadb$, $bdac$ with $dbac$,
and $acbd$ with $cabd$. The two allocations in each pair have the
same probability. Every other allocation has probability zero. Hence two permutations that give
the same profile $\pi R$ also give the same lottery. The rule is
\emph{symmetric} and therefore satisfies \emph{lottery ETE}.

At $R$, four orders give $acdb$ and four give $cadb$. Each
of $bdac,dbac,acbd,cabd$ occurs in one order. Thus RP gives positive probability
to all six allocations, and each is \emph{Pareto efficient}.
Suppose agent~1 receives $b$ and agent~2 receives $d$. Agent~2 must
choose last, since $d$ is last in $R_2$. Agent~4 ranks $b$ first and
must therefore choose after agent~1. Agent~1 ranks $a$ above $b$, so
agent~3 must take $a$ before agent~1 chooses. Only the order
$(3,1,4,2)$ gives $bdac$. Thus
\[
 \psi_{bdac}(R)=\frac16\ne\frac1{24}=\RP_{bdac}(R).
\]
The individual assignment probabilities for agents~3 and~4, in
the object order $a,b,c,d$, are
\[
 \begin{aligned}
 (p_{3,x}^\psi(R))_{x\in X}
 &=(p_{3,x}^{\RP}(R))_{x\in X}=(8,4,0,12)/24,\\
 (p_{4,x}^\psi(R))_{x\in X}
 &=(p_{4,x}^{\RP}(R))_{x\in X}=(0,12,8,4)/24.
 \end{aligned}
\]
Since $R_1=R_2$, \emph{marginal ETE} and feasibility imply
\[
 p_{i,x}^\psi(R)=\frac{1-p_{3,x}^\psi(R)-p_{4,x}^\psi(R)}2
 =p_{i,x}^{\RP}(R)\qquad(i\in\{1,2\},\ x\in X).
\]
For agents~1 and~2 the vector in object order $a,b,c,d$ is
$(8,4,8,4)/24$. At any relabeling $\pi R$, $\psi$ selects the relabelings
of the six \emph{Pareto efficient} allocations at $R$. At profiles other
than the relabelings of $R$, $\psi$ equals RP\@. Thus $\psi$ is \emph{ex post
Pareto efficient}. By \emph{symmetry}, the marginal equalities at $R$
also hold at every $\pi R$. We therefore have
\[
 p_{i,x}^\psi(Q)=p_{i,x}^{\RP}(Q)
 \qquad(i\in N,\ x\in X,\ Q\in\R).
\]
The \emph{SD-strategy-proofness} inequalities involve only these
individual assignment probabilities. Since RP is \emph{SD-strategy-proof} \citep{BM2001}, so is $\psi$.
Since $\psi$ is \emph{ex post Pareto efficient}, satisfies \emph{lottery ETE},
and differs from RP, Theorem~\ref{thm:main} implies that $\psi$ is not \emph{OSP}.
\end{example}

\appendix
\numberwithin{lemma}{section}
\numberwithin{proposition}{section}
\numberwithin{definition}{section}
\section{Pairwise efficiency under OSP}
\label{app:osp-pairwise}

This appendix proves the first statement of
Theorem~\ref{thm:osp-pairwise}. The argument was outlined in
Section~\ref{sec:efficiency}. Throughout, the market is balanced,
$|N|=|X|=n$, and $f:\R\to\M$ is a deterministic rule that is
\emph{OSP-implementable} and \emph{pairwise efficient}. As noted in
Section~\ref{sec:model}, $f$ is \emph{strategy-proof} in the sense
of~\eqref{eq:deterministic-sp}. We assume $n\geq3$, because \emph{pairwise} and
\emph{Pareto efficiency} coincide for $n\leq2$. Only Lemma~\ref{lem:pw-D},
which we also use in Section~\ref{sec:results}, is stated for every
\emph{OSP-implementable} deterministic rule with $|X|\geq|N|\geq1$. We use
\emph{pairwise efficiency} only in
Lemmas~\ref{lem:pw-tb}, \ref{lem:pw-A}, and~\ref{lem:pw-K}, each time
for an exchange between two agents.

We also call a strict preference order $t\in\cP$ a \emph{type}. We write
$(a,b,\dots)$ for an arbitrary type that ranks $a$ first and $b$ second,
and $(a,\dots,z)$ for an arbitrary type that ranks $a$ first and $z$ last.
For each $i\in N$, let $S_i$ be a nonempty subset of $\cP$. Write
$\bS=\prod_{i\in N}S_i$ for the resulting product set of profiles and
$S_{-i}=\prod_{j\ne i}S_j$. For $i\in N$, let
\[
 P_i(\bS)=\{f_i(R):R\in\bS\}
\]
be the set of objects that are \emph{possible} for $i$ on $\bS$.
A type $t\in S_i$ is \emph{determined on} $\bS$ if some $x\in X$ satisfies
\[
 f_i(t,R_{-i})=x\qquad\text{for all }R_{-i}\in S_{-i}.
\]
Write $\delta_i(t,\bS)$ for the object received by type $t$ when
$t$ is determined on $\bS$. The set of objects received by these types is
\[
 Y_i(\bS)=\{\delta_i(t,\bS):t\in S_i\text{ determined on }\bS\}.
\]
Let $\bS'=\prod_{i\in N}S_i'\subseteq\bS$. Then
$P_i(\bS')\subseteq P_i(\bS)$ for each $i\in N$.
If $t\in S_i'$ is determined on $\bS$, then $t$ is determined on $\bS'$
with $\delta_i(t,\bS')=\delta_i(t,\bS)$ because $S_{-i}'\subseteq S_{-i}$.

\subsection{Determined types}\label{app:pw-D}

\begin{lemma}[Property (D)]\label{lem:pw-D}
Let $f$ be any \emph{OSP-implementable} deterministic rule on the full strict
domain, with $|X|\geq|N|\geq1$. For every product set $\bS$ containing at least two profiles, there are an agent $i$
with $|S_i|\geq2$ and a type $t\in S_i$ that is determined on $\bS$.
\end{lemma}
\begin{proof}
By \citet[Theorem~5]{PT2023Simplicity}, $f$ has a perfect-information
implementation in which at most one action at each agent's turn leaves
the agent's object undecided. Fix an action that Nature chooses with
positive probability at the root (Section~\ref{sec:model}). Since $f$
is deterministic, prescribed play must still give $f(R)$ at every $R\in\R$.

Fix a product set $\bS$ containing at least two profiles.
If prescribed play reaches the same terminal history at
every $R\in\bS$, then $f$ is constant on $\bS$.
Some $j\in N$ has $|S_j|\geq2$, and every type in $S_j$ is
determined on $\bS$.

Otherwise, let $h$ be the first history where the profiles in $\bS$
prescribe different actions. All profiles in $\bS$ reach $h$. Let $i$
be the agent who acts there. At $h$, the prescribed action depends
only on $i$'s type, so at least two types in $S_i$ prescribe different
actions. Hence some $t\in S_i$ prescribes an action at $h$ that
clinches an object $x$. Then
\[
 f_i(t,R_{-i})=x\qquad\text{for every }R_{-i}\in S_{-i}.
\]
Thus $t$ is determined on $\bS$.
\end{proof}

\begin{lemma}\label{lem:pw-box}
Let $\bS$ be a product set, $i$ an agent, $P=P_i(\bS)$, and $Y=Y_i(\bS)$.
\begin{enumerate}[label=\textup{(\alph*)},nosep]
\item If $t\in S_i$ is determined on $\bS$, then
$\delta_i(t,\bS)=\topof{t}{P}$.
\item If $t\in S_i$ and $y\in Y$, then $f_i(t,R_{-i})\succeq_ty$ for all
$R_{-i}\in S_{-i}$.
\item A type $t\in S_i$ is determined on $\bS$ if and only if
$\topof{t}{P}\in Y$.
\end{enumerate}
\end{lemma}
\begin{proof}
(b) Let $y=\delta_i(t',\bS)$. By \emph{strategy-proofness},
$f_i(t,R_{-i})\succeq_tf_i(t',R_{-i})=y$.
(a) Take any $x\in P$. Then $x=f_i(t',R_{-i})$ for some $(t',R_{-i})\in\bS$.
By \emph{strategy-proofness}, $\delta_i(t,\bS)=f_i(t,R_{-i})\succeq_tx$.
Since $\delta_i(t,\bS)\in P$, we have $\delta_i(t,\bS)=\topof{t}{P}$.
(c) ``Only if'' is (a). If $y=\topof{t}{P}\in Y$, then by (b),
$f_i(t,R_{-i})\succeq_ty$, and $f_i(t,R_{-i})\in P$, so
$f_i(t,R_{-i})=y$ for all $R_{-i}\in S_{-i}$.
\end{proof}

\subsection{The greedy tree}\label{app:pw-tree}

For $\varnothing\ne O\subseteq X$ and $D\subseteq X$, let
\[
 T(O,D)=\{t\in\cP:\ \topof{t}{O}\notin D\}.
\]
Then $T(X,\varnothing)=\cP$. If $D\subsetneq O$, take any $w\in O\setminus D$.
Exactly $n!/|O|$ types $t$ satisfy $\topof{t}{O}=w$. Since $n\geq3$,
there are at least two such types, so $|T(O,D)|\geq2$.

\begin{definition}[Greedy tree]\label{def:pw-tree}
The tree $\cT$ is defined recursively. Every node $\nu$ carries a product set
$\bS(\nu)=\prod_iS_i(\nu)$, a set $K(\nu)\subseteq N$ of \emph{clinched}
agents with an object $x_i(\nu)$ for each $i\in K(\nu)$, and a pair
$(O_i(\nu),D_i(\nu))$ of sets of objects for each $i\notin K(\nu)$. We
write
\[
 \begin{gathered}
 U(\nu)=X\setminus\{x_i(\nu):i\in K(\nu)\},\qquad
 W_i(\nu)=O_i(\nu)\setminus D_i(\nu),\\
 P_i(\nu)=P_i(\bS(\nu)),\qquad Y_i(\nu)=Y_i(\bS(\nu)),\\
 S_{-i}(\nu)=\prod_{j\ne i}S_j(\nu).
 \end{gathered}
\]
An agent $\ell\notin K(\nu)$ is a \emph{lurker} at $\nu$ if
$|W_\ell(\nu)|=1$. If $W_\ell(\nu)=\{g\}$, we say that $\ell$
\emph{lurks} $g$ at $\nu$.

\emph{Root:} $\bS=\R$, $K=\varnothing$, and $(O_i,D_i)=(X,\varnothing)$ for
all $i$.

\emph{Leaves:} the nodes with $K(\nu)=N$.

\emph{Mover:} at a node $\nu$ with $K(\nu)\ne N$, let $E(\nu)$ be the set
of agents $i\notin K(\nu)$ who have a type determined on $\bS(\nu)$.
Choose the mover $m(\nu)\in E(\nu)$ by a fixed rule. If $E(\nu)$
contains a lurker at $\nu$, the rule must choose a lurker. We call
this requirement the \emph{priority of lurkers}.

\emph{Children:} let $m=m(\nu)$. For every $t\in S_m(\nu)$ that is
determined on $\bS(\nu)$, there is a \emph{clinch child} $\nu[t]$ with
\[
 S_m(\nu[t])=\{t\},\qquad K(\nu[t])=K(\nu)\cup\{m\},\qquad
 x_m(\nu[t])=\delta_m(t,\bS(\nu)).
\]
Let $S_m^u$ be the set of types in $S_m(\nu)$ that are not determined on
$\bS(\nu)$. If $S_m^u\ne\varnothing$, there is also a \emph{pass child}
$\nu\pass$. We say that $m$ \emph{passes} at $\nu$. At this child,
\[
 \begin{aligned}
 S_m(\nu\pass)&=S_m^u, & K(\nu\pass)&=K(\nu),\\
 O_m(\nu\pass)&=P_m(\nu), & D_m(\nu\pass)&=D_m(\nu)\cup Y_m(\nu).
 \end{aligned}
\]
At each child, every $i\ne m$ keeps the same set of types $S_i$ as at
$\nu$. An agent $i\in K(\nu)$ keeps $x_i$. An agent
$i\notin K(\nu)\cup\{m\}$ keeps $(O_i,D_i)$.

The ancestors of $\eta$ are the nodes on the path from the root to
$\eta$, including $\eta$. If $\nu$ is an ancestor of $\eta$, then
$\eta$ is a descendant of $\nu$. We say \emph{strict ancestor} or
\emph{strict descendant} when $\nu\ne\eta$.
\end{definition}

\begin{lemma}\label{lem:pw-inv}
The tree $\cT$ is well defined and finite, and at every node $\nu$:
\begin{enumerate}[label=\textup{(\roman*)},nosep]
\item For $i\in K(\nu)$, $S_i(\nu)$ is a singleton and
$f_i(R)=x_i(\nu)$ for all $R\in\bS(\nu)$. Consequently, the objects
$x_i(\nu)$, $i\in K(\nu)$, are distinct,
$|U(\nu)|=|N\setminus K(\nu)|$, and $f_i(R)\in U(\nu)$ for all
$i\notin K(\nu)$ and $R\in\bS(\nu)$.
\item For $i\notin K(\nu)$: $S_i(\nu)=T(O_i(\nu),D_i(\nu))$; either
$(O_i(\nu),D_i(\nu))=(X,\varnothing)$ or
$\varnothing\ne D_i(\nu)\subsetneq O_i(\nu)$; $|S_i(\nu)|\geq2$; and
$P_i(\nu)\subseteq O_i(\nu)\cap U(\nu)$.
\item For $i\notin K(\nu)$, $R\in\bS(\nu)$, and
$d\in D_i(\nu)$: $f_i(R)\succeq_{R_i}d$.
\item If $m=m(\nu)$ passes at $\nu$, then
$D_m(\nu)\subseteq P_m(\nu)$ and
$D_m(\nu)\cup Y_m(\nu)\subsetneq P_m(\nu)$.
\end{enumerate}
For every profile $R$, exactly one leaf $\eta$ satisfies $R\in\bS(\eta)$,
and $\bS(\eta)=\{R\}$. The nodes $\nu$ with $R\in\bS(\nu)$ form the
path from the root to $\eta$ (the \emph{path of $R$}).
\end{lemma}
\begin{proof}
Statements (i)--(iii) hold at the root.
Suppose that they hold at a node $\nu$ with $K(\nu)\ne N$. We show that
the mover and the children of $\nu$ are defined, that (iv) holds at
$\nu$, and that (i)--(iii) hold at every child of $\nu$. By (ii), the
set $\bS(\nu)$ contains at least two profiles, and by (i) and (ii), the agents
$j$ with $|S_j(\nu)|\geq2$ are exactly those outside $K(\nu)$. By
Property~(D), $E(\nu)\neq\varnothing$, so the mover and the children are
defined.

At a clinch child $\nu[t]$, $m$ receives $\delta_m(t,\bS(\nu))$ at
every $R\in\bS(\nu[t])$. For each $j\ne m$, $S_j$ stays the same.
Previously clinched agents keep their objects. For the other
unclinched agents, $O_j$ and $D_j$ also stay the same. Since
$\bS(\nu[t])\subseteq\bS(\nu)$, (i)--(iii) hold at $\nu[t]$.
In particular, each unclinched agent receives an object in $U(\nu[t])$
because $f(R)$ is a bijection.

Now let $S=S_m(\nu)$, $O=O_m(\nu)$, $D=D_m(\nu)$, $P=P_m(\nu)$,
$Y=Y_m(\nu)$, and $D'=D\cup Y$, and suppose $S^u_m\ne\varnothing$. Note that
$Y\ne\varnothing$ because $m\in E(\nu)$, and $P\subseteq O$ by (ii).

($\alpha$) \emph{$S^u_m=\{t\in S:\topof{t}{P}\notin D'\}$.} Let
$t\in S$. If $\topof{t}{P}\in Y$, then $t$ is determined by
Lemma~\ref{lem:pw-box}(c). If $\topof{t}{P}=d\in D$, then for all
$R_{-m}\in S_{-m}(\nu)$ we have $f_m(t,R_{-m})\succeq_td$ by (iii) and
$f_m(t,R_{-m})\in P$, hence $f_m(t,R_{-m})=d$. So $t$ is determined in
this case as well. Conversely, if $t$ is determined, then
$\topof{t}{P}\in Y$ by Lemma~\ref{lem:pw-box}(a).

($\beta$) \emph{$D\subseteq P$.} Suppose, to the contrary, that
$d\in D\setminus P$. For each $w\in O\setminus D$, the type
$t_w=(w,d,\dots)$ belongs to $S=T(O,D)$, and
$f_m(t_w,R_{-m})\in\{w,d\}$ by (iii). Since $d\notin P$, this type is
determined with object $w$. It follows that
$O\setminus D\subseteq Y\subseteq P$. For every $t\in S$, we then have
$\topof{t}{O}\in O\setminus D\subseteq P\subseteq O$ and therefore
$\topof{t}{P}=\topof{t}{O}\in Y$, so $t$ is determined. This contradicts
$S^u_m\ne\varnothing$.

($\gamma$) \emph{$D'\subsetneq P$.} We have $D'\subseteq P$ by
($\beta$). If $D'=P$, then every $t\in S$ has $\topof{t}{P}\in D'$ and
is determined by ($\alpha$), which again contradicts
$S^u_m\ne\varnothing$.

($\delta$) \emph{$S^u_m=T(P,D')$.} By ($\alpha$), $S_m^u=S\cap T(P,D')$.
Take $t\in T(P,D')$. If $d=\topof{t}{O}\in D$, then
$d\in P\subseteq O$ by ($\beta$), so $\topof{t}{P}=d\in D'$, contrary
to $t\in T(P,D')$. Hence $t\in T(O,D)=S$.

Parts ($\beta$) and ($\gamma$) prove (iv) at $\nu$. At $\nu\pass$,
(ii) for $m$ follows from ($\gamma$), ($\delta$), and
$P_m(\nu\pass)\subseteq P=O_m(\nu\pass)$. For $R\in\bS(\nu\pass)$,
$f_m(R)\succeq_{R_m}d$ follows from (iii) at $\nu$ for $d\in D$ and
from Lemma~\ref{lem:pw-box}(b) for $d\in Y$. For $j\ne m$, the pass
preserves $S_j$ and the clinched object or the pair $(O_j,D_j)$.
Thus (i)--(iii) for $j\ne m$ hold on $\bS(\nu\pass)\subseteq\bS(\nu)$.
The children partition $\bS(\nu)$ into strictly smaller sets, so $\cT$
is finite and each $R$ reaches a unique leaf. At a leaf all agents
have clinched, so (i) implies that the leaf contains only $R$.
\end{proof}

For a child $\nu'$ of a node $\nu$ and $i\notin K(\nu')$,
\[
 \begin{gathered}
 U(\nu')\subseteq U(\nu),\qquad P_i(\nu')\subseteq P_i(\nu),\\
 O_i(\nu')\subseteq O_i(\nu),\qquad D_i(\nu')\supseteq D_i(\nu),
 \end{gathered}
\]
and $(O_i(\nu'),D_i(\nu'))=(O_i(\nu),D_i(\nu))$ unless $\nu'=\nu\pass$
and $i=m(\nu)$. Moreover, whenever $m=m(\nu)$ passes,
$W_m(\nu\pass)\subseteq P_m(\nu\pass)$. To see this, let
$w\in W_m(\nu\pass)$. Since $w\in P_m(\nu)$, we have $w=f_m(R)$ for some
$R\in\bS(\nu)$. The type $R_m$ is not determined on $\bS(\nu)$, because
otherwise $w\in Y_m(\nu)\subseteq D_m(\nu\pass)$. Hence
$R\in\bS(\nu\pass)$ and $w\in P_m(\nu\pass)$.

\subsection{Unblocked objects are possible}\label{app:pw-unblocked}

\begin{lemma}\label{lem:pw-tb}
Let $\nu$ be a node, $R\in\bS(\nu)$, $i\notin K(\nu)$, and $g\in U(\nu)$.
If
\[
 \topof{R_i}{U(\nu)}=g,\qquad
 x\succ_{R_j}g
 \quad\bigl(j\notin K(\nu)\cup\{i\},\ x\in U(\nu)\setminus\{g\}\bigr),
\]
then $f_i(R)=g$.
\end{lemma}
\begin{proof}
By Lemma~\ref{lem:pw-inv}(i), the agents outside $K(\nu)$ receive exactly
the objects of $U(\nu)$ at $R$. Suppose $f_j(R)=g$ for some $j\ne i$.
Then $j\notin K(\nu)$ and $f_i(R)\in U(\nu)\setminus\{g\}$. By hypothesis,
\[
 g\succ_{R_i}f_i(R),\qquad f_i(R)\succ_{R_j}g.
\]
This contradicts \emph{pairwise efficiency}.
\end{proof}

\begin{definition}\label{def:pw-block}
An agent $j\notin K(\nu)$ \emph{blocks} an object $g\in U(\nu)$ at $\nu$
if $W_j(\nu)=\{g\}$ and $D_j(\nu)\cap U(\nu)\ne\varnothing$. A blocker of
$g$ lurks $g$.
\end{definition}

\begin{lemma}\label{lem:pw-f5}
At any node $\nu$, the following hold.
\begin{enumerate}[label=\textup{(\alph*)},ref=(\alph*),nosep]
\item\label{item:unblocked-possible} Let $i\notin K(\nu)$ and
$g\in U(\nu)\setminus D_i(\nu)$. If no agent $j\ne i$ blocks $g$,
then $g\in P_i(\nu)$.
\item\label{item:blocked-pass} If $m=m(\nu)$ passes, every object of
$U(\nu)\setminus P_m(\nu)$ is blocked at $\nu$ by some $j\ne m$.
\end{enumerate}
\end{lemma}
\begin{proof}
For part~\ref{item:unblocked-possible}, we construct $R\in\bS(\nu)$
satisfying the hypothesis of Lemma~\ref{lem:pw-tb}. The types of
the clinched agents are already fixed.

\emph{Agent $i$.} If $g\in W_i(\nu)$, let $R_i=(g,\dots)$. Otherwise,
$g\notin O_i(\nu)$ because $g\notin D_i(\nu)$. In this case, take
$R_i=(g,w,\dots)$ with $w\in W_i(\nu)$. In both cases,
$\topof{R_i}{O_i(\nu)}\in W_i(\nu)$, so
$R_i\in S_i(\nu)$, and $R_i$ ranks $g$ first.

\emph{Agents $j\notin K(\nu)\cup\{i\}$.} If there is
$w\in W_j(\nu)\setminus\{g\}$, let $R_j=(w,\dots,g)$. Otherwise,
$W_j(\nu)=\{g\}$, and since $j$ does not block $g$,
$D_j(\nu)\cap U(\nu)=\varnothing$. Hence $O_j(\nu)\cap U(\nu)=\{g\}$.
In this case, let $R_j$ rank the objects of $U(\nu)\setminus\{g\}$ first, then $g$,
then all other objects. Then $\topof{R_j}{O_j(\nu)}=g$. In both cases,
$R_j\in S_j(\nu)$ and $x\succ_{R_j}g$ for every
$x\in U(\nu)\setminus\{g\}$.

By Lemma~\ref{lem:pw-tb}, $f_i(R)=g$.

For part~\ref{item:blocked-pass}, suppose that $m$ passes, and let
$g\in U(\nu)\setminus P_m(\nu)$. Then $g\notin D_m(\nu)$, because
$D_m(\nu)\subseteq P_m(\nu)$ by Lemma~\ref{lem:pw-inv}(iv). By
part~\ref{item:unblocked-possible}, some $j\ne m$ blocks $g$.
\end{proof}

\subsection{Lurkers}\label{app:pw-lurkers}

\begin{lemma}\label{lem:pw-lurk}
Let $\ell$ lurk $g$ at a node $\nu$, and write $D=D_\ell(\nu)$. Then
$O_\ell(\nu)=D\cup\{g\}$, $g\notin D\ne\varnothing$, and
$S_\ell(\nu)=\{t:\topof{t}{D\cup\{g\}}=g\}$.
\begin{enumerate}[label=\textup{(L\arabic*)},nosep]
\item $f_\ell(R)\in\{g,\topof{R_\ell}{D}\}$ for all $R\in\bS(\nu)$.
\item For every $R_{-\ell}\in S_{-\ell}(\nu)$ and $t,t'\in S_\ell(\nu)$,
\[
 f_\ell(t,R_{-\ell})=g\quad\Longleftrightarrow\quad
 f_\ell(t',R_{-\ell})=g.
\]
\item If $g\in P_\ell(\nu)$ and some type of $\ell$ is determined on
$\bS(\nu)$, then every $t\in S_\ell(\nu)$ is determined on $\bS(\nu)$
with object $g$. If $g\notin P_\ell(\nu)$, then every
$t\in S_\ell(\nu)$ is determined on $\bS(\nu)$ with object
$\topof{t}{D}$. In particular, a lurker never passes, and $\ell$ lurks $g$,
with unchanged $O_\ell$, $D_\ell$, and $S_\ell$, at every descendant of
$\nu$ at which $\ell$ is not clinched.
\item If $D\not\subseteq U(\nu)$, then $f_\ell(R)=g$ for all
$R\in\bS(\nu)$.
\item If $m(\nu)$ is not a lurker at $\nu$, then no type of $\ell$ is
determined on $\bS(\nu)$, $g\in P_\ell(\nu)$ \textup{(}so
$g\in U(\nu)$\textup{)}, $D\subseteq U(\nu)$, and $\ell$ blocks $g$ at
$\nu$.
\end{enumerate}
\end{lemma}
\begin{proof}
(L1) $f_\ell(R)\in P_\ell(\nu)\subseteq D\cup\{g\}$ and, by
Lemma~\ref{lem:pw-inv}(iii), $f_\ell(R)\succeq_{R_\ell}d$ for all
$d\in D$.
(L2) If $f_\ell(t,R_{-\ell})=g\ne f_\ell(t',R_{-\ell})$ with
$t,t'\in S_\ell(\nu)$, then $f_\ell(t',R_{-\ell})\in D$ and
$g\succ_{t'}f_\ell(t',R_{-\ell})$, contradicting \emph{strategy-proofness}.
(L3) Let $g\in P_\ell(\nu)$. Every $t\in S_\ell(\nu)$ has
$\topof{t}{P_\ell(\nu)}=g$. If some type is determined, its object is $g$
by Lemma~\ref{lem:pw-box}(a), so $g\in Y_\ell(\nu)$ and all types are
determined with object $g$ by Lemma~\ref{lem:pw-box}(c). If
$g\notin P_\ell(\nu)$, then $f_\ell(R)\in D$ for all $R\in\bS(\nu)$, and
therefore $f_\ell(R)=\topof{R_\ell}{D}$ by (L1). In both cases, all
types of $\ell$ are determined whenever $\ell\in E(\nu)$, so $\ell$
cannot pass. While $\ell$ remains unclinched, $O_\ell$, $D_\ell$, and
$S_\ell$ can change only if $\ell$ passes. They therefore stay the same.
(L4) Let $d\in D\setminus U(\nu)$, $R\in\bS(\nu)$, and
$t=(g,d,\dots)\in S_\ell(\nu)$. By (L1),
$f_\ell(t,R_{-\ell})\in\{g,d\}$, and $d\notin U(\nu)$, so
$f_\ell(t,R_{-\ell})=g$. By (L2), $f_\ell(R)=g$.
(L5) By the priority of lurkers, $\ell\notin E(\nu)$. By (L3),
$g\in P_\ell(\nu)\subseteq U(\nu)$. By (L4), $D\subseteq U(\nu)$. As
$D\ne\varnothing$, $\ell$ blocks $g$.
\end{proof}

\begin{lemma}\label{lem:pw-A}
Let $\ell$ lurk $g$ at a node $\nu$, let
$i\notin K(\nu)\cup\{\ell\}$, let $u\in D_\ell(\nu)$, and let
$t=(u,g,\dots)\in S_i(\nu)$. If $g\in D_i(\nu)\cup Y_i(\nu)$, then
$f_i(R)=u$ and $f_\ell(R)=g$ for all $R\in\bS(\nu)$ with $R_i=t$. In
particular, $t$ is determined on $\bS(\nu)$ and $u\in Y_i(\nu)$.
\end{lemma}
\begin{proof}
Let $R\in\bS(\nu)$ with $R_i=t$, let
$t_\ell=(g,u,\dots)\in S_\ell(\nu)$, and let
$R'=(t_\ell,R_{-\ell})\in\bS(\nu)$. By Lemma~\ref{lem:pw-inv}(iii) if
$g\in D_i(\nu)$, or by Lemma~\ref{lem:pw-box}(b) if $g\in Y_i(\nu)$,
the type $t$ of agent $i$ receives an object $\succeq_tg$ at $R$ and at
$R'$, that is, an object in $\{u,g\}$. By (L1),
$f_\ell(R')\in\{g,u\}$. If $f_\ell(R')=u$, then $f_i(R')=g$, and $i$
prefers $u$ to $g$ while $\ell$ prefers $g$ to $u$, contradicting
\emph{pairwise efficiency}. Thus $f_\ell(R')=g$. By (L2),
$f_\ell(R)=g$, so $f_i(R)=u$.
\end{proof}

\begin{lemma}\label{lem:pw-K}
Let $i=m(\nu)$, let $t\in S_i(\nu)$ be determined on $\bS(\nu)$ with
object $g$, and let $\ell\ne i$ lurk $g$ at $\nu$. Then $g\succ_tu$ for
every $u\in D_\ell(\nu)$.
\end{lemma}
\begin{proof}
Suppose that $u\succ_tg$ for some $u\in D_\ell(\nu)$. Let
$R\in\bS(\nu)$ be a profile with $R_i=t$ and $R_\ell=(g,u,\dots)$. Then
$f_i(R)=g$, and therefore $f_\ell(R)=u$ by (L1). Agent $i$ prefers $u$
to $g$, and $\ell$ prefers $g$ to $u$. This contradicts \emph{pairwise
efficiency}.
\end{proof}

\subsection{A passing agent retains an object that no other agent lurks}\label{app:pw-nobad}

\begin{definition}\label{def:pw-bad}
A node $\nu$ is a \emph{bad pass} if $m=m(\nu)$ is not a lurker at
$\nu$, $m$ passes at $\nu$, and every object of
$W_m(\nu\pass)=P_m(\nu)\setminus(D_m(\nu)\cup Y_m(\nu))$ is lurked at
$\nu$ by some agent.

An agent $\ell$ \emph{becomes a lurker of $g$ at $\nu$} if
$\ell=m(\nu)$ is not a lurker at $\nu$, $\ell$ passes at $\nu$, and
$W_\ell(\nu\pass)=\{g\}$. By \textup{(L3)}, an agent $\ell$ who lurks $g$ at a
node $\eta$ became a lurker of $g$ at exactly one strict ancestor of
$\eta$. Denote that ancestor by $c_\eta(\ell)$. Agent $\ell$ lurks
$g$ at every node from $c_\eta(\ell)\pass$ through $\eta$, and
$O_\ell(\eta)=P_\ell(c_\eta(\ell))$.
For two lurkers $\ell\ne\ell'$ at $\eta$, the nodes $c_\eta(\ell)$ and
$c_\eta(\ell')$ are distinct ancestors of $\eta$. Agent $\ell$ is \emph{older}
than $\ell'$ if $c_\eta(\ell)$ is an ancestor of $c_\eta(\ell')$.
\end{definition}

\begin{lemma}\label{lem:pw-P}
Let $\eta$ be a node such that no strict ancestor of $\eta$ is a bad
pass.
\begin{enumerate}[label=\textup{(P\arabic*)},nosep]
\item Distinct lurkers at $\eta$ lurk distinct objects.
\item If $\ell$ lurks $g$ at $\eta$ and $g\in U(\eta)$, then
$g\in P_\ell(\eta)$.
\item If $\ell$ lurks $g$ at an ancestor $\nu$ of $\eta$ and
$g\in U(\eta)$, then $\ell$ lurks $g$ at $\eta$.
\item If $\ell$ and $\ell'$ lurk $g$ and $g'$, respectively, at $\eta$ and $\ell$ is
older than $\ell'$, then $g'\in D_\ell(\eta)$ and
$g\notin O_{\ell'}(\eta)$.
\item Every object of $U(\eta)$ that is not lurked at $\eta$ belongs to
$D_\ell(\eta)$ for every lurker $\ell$ at $\eta$.
\end{enumerate}
\end{lemma}
\begin{proof}
The hypothesis also holds for every ancestor of $\eta$, so each statement
may be used at ancestors once it is proved.

(P1) Suppose distinct agents $\ell,\ell'\in N$ lurk the same object $g\in X$
at $\eta$. Let $\ell$ be the older agent and let $c'=c_\eta(\ell')$.
Agent $\ell$ already lurks $g$ at $c'$. Agent $\ell'$ is not yet a
lurker at $c'$ and passes there with $W_{\ell'}({c'}\pass)=\{g\}$.
Thus $c'$ is a bad pass at a strict ancestor of $\eta$, a contradiction.

(P2) Let $R_\ell=(g,\dots)\in S_\ell(\eta)$. For each
$j\notin K(\eta)\cup\{\ell\}$, we have $W_j(\eta)\ne\{g\}$ by (P1).
For each such $j$, take $w\in W_j(\eta)\setminus\{g\}$ and
$R_j=(w,\dots,g)\in S_j(\eta)$. By Lemma~\ref{lem:pw-tb},
$f_\ell(R)=g$.

(P3) Let $\nu=\nu_0,\nu_1,\dots,\nu_q=\eta$ be the path from $\nu$ to
$\eta$ and suppose $\ell$ lurks $g$ at $\nu_k$, $k<q$. If
$m(\nu_k)\ne\ell$, then $\ell$ lurks $g$ at $\nu_{k+1}$. If $m(\nu_k)=\ell$,
then $g\in U(\eta)\subseteq U(\nu_k)$, so $g\in P_\ell(\nu_k)$ by (P2),
and every type of $\ell$ clinches $g$ at $\nu_k$ by (L3).
Then $g\notin U(\nu_{k+1})$, contradicting $g\in U(\eta)$.

(P4), first part. Let $c=c_\eta(\ell)$ and $c'=c_\eta(\ell')$. Since
$\ell$ is older, $c$ is a strict ancestor of $c'$. Suppose
$g'\notin D_\ell(\eta)$. By (P1), $g'\ne g$. Hence
$g'\notin O_\ell(\eta)=P_\ell(c)$. Also,
\[
 g'\in W_{\ell'}({c'}\pass)\subseteq P_{\ell'}(c')
 \subseteq U(c')\subseteq U(c).
\]
Since $\ell$ passes at $c$, Lemma~\ref{lem:pw-f5}\ref{item:blocked-pass}
implies that some $j\ne\ell$ blocks $g'$ at $c$. Thus $j$ lurks $g'$
at $c$. Since $g'\in U(c')$, (P3) implies that $j$ lurks $g'$ at
$c'$. Agent $\ell'$ does not yet lurk any object at $c'$, so
$j\ne\ell'$. At $c'$, agent $\ell'$ passes and
$W_{\ell'}({c'}\pass)=\{g'\}$. By definition, $c'$ is a bad pass.
This contradicts the hypothesis that no strict ancestor of $\eta$ is a
bad pass.

(P4), second part. Suppose $g\in O_{\ell'}(\eta)=P_{\ell'}(c')$.
Since $g\ne g'$ and $W_{\ell'}(\eta)=\{g'\}$, we have
$g\in D_{\ell'}(\eta)=D_{\ell'}(c')\cup Y_{\ell'}(c')$. Agent $\ell$
lurks $g$ at $c'$. We have just proved $g'\in D_\ell(\eta)$. By
(L3), $D_\ell(c')=D_\ell(\eta)$, so $g'\in D_\ell(c')$. Let
$t=(g',g,\dots)$. Since
$g'\in W_{\ell'}({c'}\pass)\subseteq W_{\ell'}(c')$, $t\in S_{\ell'}(c')$.
By Lemma~\ref{lem:pw-A} at $c'$ with $i=\ell'$ and $u=g'$, $t$
is determined on $\bS(c')$ with object $g'$. Hence
$g'\in Y_{\ell'}(c')\subseteq D_{\ell'}({c'}\pass)$, contradicting
$g'\in W_{\ell'}({c'}\pass)$.

(P5) Take $x\in U(\eta)$ that no agent lurks at $\eta$. Let $\ell$
lurk $g$ at $\eta$ and let $c=c_\eta(\ell)$. Then $x\ne g$.
Suppose $x\notin D_\ell(\eta)$. Since
$O_\ell(\eta)\setminus D_\ell(\eta)=\{g\}$, we have
$x\notin O_\ell(\eta)=P_\ell(c)$. Also $x\in U(\eta)\subseteq U(c)$.
Agent $\ell$ passes at $c$, so by
Lemma~\ref{lem:pw-f5}\ref{item:blocked-pass}, some $j\ne\ell$ blocks
$x$ at $c$. Thus $j$ lurks $x$ at $c$. Since $x\in U(\eta)$, (P3)
implies that $j$ lurks $x$ at $\eta$, contrary to the choice of $x$.
\end{proof}

\begin{proposition}\label{prop:pw-nobad}
Let $\nu$ be a node of $\cT$ at which $m=m(\nu)$ passes.
If $m$ does not lurk any object at $\nu$, then there is an object
$x\in W_m(\nu\pass)$ that no agent lurks at $\nu$.
\end{proposition}
\begin{proof}
Suppose to the contrary that some node of $\cT$ is a bad pass.
Among all bad passes, let $\nu$ be one closest to the root.
No strict ancestor of $\nu$ is a bad pass, so Lemma~\ref{lem:pw-P}
applies at $\nu$. Let $m=m(\nu)$, $\bS=\bS(\nu)$, $U=U(\nu)$, $P=P_m(\nu)$,
$D'=D_m(\nu)\cup Y_m(\nu)$, and $W'=P\setminus D'$.
By Lemma~\ref{lem:pw-inv}, $D'\subsetneq P$, $S_m(\nu\pass)=T(P,D')$ is
the set of types of $S_m(\nu)$ that are not determined on $\bS$, and
$W'=W_m(\nu\pass)\neq\varnothing$. Let $\ell_1,\dots,\ell_r$ be the
lurkers at $\nu$, the oldest first, let $g_k$ be the object lurked by
$\ell_k$, and let $D_k=D_{\ell_k}(\nu)$. The objects $g_k$ are distinct by
(P1), and $W'\subseteq\{g_1,\dots,g_r\}$ because $\nu$ is a
bad pass. Since $m$ is not a lurker, (L5) implies that, for every $k$,
\begin{equation}\label{eq:pw-l5}
 Y_{\ell_k}(\nu)=\varnothing,\qquad
 g_k\in U,\qquad D_k\subseteq U.
\end{equation}
By (P4), $g_b\in D_a$ and $g_a\notin D_b$ for $a<b$. Let
$G=U\setminus\{g_1,\dots,g_r\}$.

\smallskip\noindent\emph{Step 1: $G\ne\varnothing$, $G\subseteq D'$, and
$G\subseteq D_k$ for all $k$.} The agents $m,\ell_1,\dots,\ell_r$ are
distinct and not clinched, so $|U|\geq r+1$ and $G\neq\varnothing$.
The inclusion $G\subseteq D_k$ is (P5). Let $x\in G$. If $x\notin P$, then by
Lemma~\ref{lem:pw-f5}\ref{item:blocked-pass}, an agent lurks $x$ at $\nu$,
contrary to $x\in G$. Thus $x\in P$. Since $W'\subseteq\{g_1,\dots,g_r\}$,
we have $x\notin W'$, so $x\in P\setminus W'=D'$.

\smallskip\noindent\emph{Step 2: test types.} Take $w\in W'$,
$x\in D'$, and any type $t=(w,x,\dots)$. Then $t\in S_m(\nu\pass)$.
For every $R\in\bS$ with $R_m=t$, Lemmas~\ref{lem:pw-inv}(iii)
and~\ref{lem:pw-box}(b) imply $f_m(R)\succeq_t x$. Since $t$ ranks
$w$ first and $x$ second, $f_m(R)\in\{w,x\}$.
Take $x\in D_k$ and any type $t=(g_k,x,\dots)$. Then
$t\in S_{\ell_k}(\nu)$. By (L1),
\[
 f_{\ell_k}(R)\in\{g_k,x\}
 \qquad(R\in\bS,\ R_{\ell_k}=t).
\]
Finally, no
type of $S_m(\nu\pass)$ is determined on $\bS(\nu\pass)$, because
$S_{-m}(\nu\pass)=S_{-m}(\nu)$.

\smallskip\noindent\emph{Step 3: if $g_a\in D'$ and $g_b\in W'$, then
$a>b$.} As $D'\cap W'=\varnothing$, $a\ne b$. Suppose $a<b$. Then
$g_b\in D_a$ by (P4). The type $t=(g_b,g_a,\dots)$
belongs to $S_m(\nu)$, because $g_b\in W'\subseteq W_m(\nu)$.
Since $g_a\in D'=D_m(\nu)\cup Y_m(\nu)$, Lemma~\ref{lem:pw-A} applies
with $\ell=\ell_a$, $g=g_a$, $i=m$, and $u=g_b$, and $t$ is determined
on $\bS$ with object $g_b$. So $g_b\in Y_m(\nu)\subseteq D'$,
contradicting $g_b\in W'$.

\smallskip\noindent\emph{Step 4: no agent outside $K(\nu\pass)$ has a
type determined on $\bS(\nu\pass)$.} By Property~(D),
$E(\nu\pass)\ne\varnothing$, so Step~4 will prove the proposition.
We have $K(\nu\pass)=K(\nu)$ and $U(\nu\pass)=U$. For every $j\ne m$,
$S_j(\nu\pass)=S_j(\nu)$. For every $j\notin K(\nu)\cup\{m\}$,
$O_j(\nu\pass)=O_j(\nu)$ and $D_j(\nu\pass)=D_j(\nu)$. Fix
$v\in G$ and $g_b\in W'$. Suppose $i\notin K(\nu)$ has a type determined
on $\bS(\nu\pass)$. By Step~2, $i\ne m$.

\smallskip\emph{Case A: $i$ is not a lurker at $\nu$.} Let
$t_i\in S_i(\nu)$ be determined on $\bS(\nu\pass)$ with object $o\in U$.
In each subcase, we exhibit $R\in\bS(\nu\pass)$ with $R_i=t_i$, so that
$f_i(R)=o$, and reach a contradiction with Step~2.
\begin{itemize}[nosep]
\item $o\in G$. By Step~1, $o\in D'\cap D_b$. Let
$R_m=R_{\ell_b}=(g_b,o,\dots)$. By Step~2, both $m$ and $\ell_b$
must receive an object in $\{g_b,o\}$. Since $i$ receives $o$, both
would have to receive $g_b$.
\item $o=g_a\in W'$. Let $R_m=(g_a,v,\dots)$ and
$R_{\ell_a}=(g_a,v,\dots)$. Then $m$ receives $v$, and $\ell_a$
receives $g_a$ or $v$, both taken.
\item $o=g_a\notin W'$. Then $a\ne b$. Let $R_{\ell_a}=(g_a,v,\dots)$,
$R_m=(g_b,v,\dots)$, and $R_{\ell_b}=(g_b,v,\dots)$. Then $\ell_a$
receives $v$, so $m$ receives $g_b$, and $\ell_b$ receives $g_b$ or
$v$, both taken.
\end{itemize}

\smallskip\emph{Case B: $i=\ell_k$ and $g_k\in P_{\ell_k}(\nu\pass)$.}
By (L3) at $\nu\pass$,
\begin{equation}\label{eq:pw-caseB}
 f_{\ell_k}(R)=g_k\qquad\text{for all }R\in\bS(\nu\pass).
\end{equation}
\emph{(B1) $g_k\notin W'$.} If $g_k\in W'$, the type $(g_k,v,\dots)$ of $m$
would receive $v$ at every $R_{-m}\in S_{-m}(\nu\pass)$ by
Step~2 and~\eqref{eq:pw-caseB}, and would therefore be determined.
\emph{(B2) $g_k\notin D'$.} If $g_k\in D'$, the type $(g_b,g_k,\dots)$ of $m$
would receive $g_b$ at every $R_{-m}\in S_{-m}(\nu\pass)$
and would therefore be determined.
\emph{(B3) For every $b$ with $g_b\in W'$, we have $g_k\notin D_b$
and $k<b$.} Take such a $b$. By (B1), $b\ne k$. Suppose $g_k\in D_b$.
By Step~2 and~\eqref{eq:pw-caseB}, $f_{\ell_b}(R)=g_b$ at every
$R\in\bS(\nu\pass)$ with $R_{\ell_b}=(g_b,g_k,\dots)$.
By (L2), $\ell_b$ therefore receives $g_b$ at every profile of
$\bS(\nu\pass)$. Whenever $m$ reports $(g_b,v,\dots)$ on
$\bS(\nu\pass)$, $m$ must therefore receive $v$. The report is
determined on $\bS(\nu\pass)$, contrary to Step~2.
Hence $g_k\notin D_b$. If $b<k$, then $g_k\in D_b$ by (P4), so $k<b$.

By~\eqref{eq:pw-l5}, there is $R\in\bS$ with $f_{\ell_k}(R)\ne g_k$.
By~\eqref{eq:pw-caseB}, $R_m\notin S_m(\nu\pass)$, so $R_m$ is determined
on $\bS$. Let $y=\delta_m(R_m,\bS)\in Y_m(\nu)\subseteq D'$.
At $\nu$, agent $m$ clinches $y$ by reporting $R_m$. At the child
$\nu[R_m]$, we have $R\in\bS(\nu[R_m])$ and $y\notin U(\nu[R_m])$.
If $y\in D_k$,
then (L4) at $\nu[R_m]$ implies $f_{\ell_k}(R)=g_k$, contrary to
our choice of $R$. Hence $y\notin D_k$.

By Step~1, $G\subseteq D_k$. Thus $y\in U\setminus G=\{g_1,\ldots,g_r\}$.
Let $a$ satisfy $y=g_a$. Since $y\in D'$ and $g_k\notin D'$ by (B2),
$a\ne k$. If $k<a$, then $y=g_a\in D_k$ by (P4), contrary to
$y\notin D_k$. Hence $a<k$. For the index $b$ fixed in Step~4,
$g_b\in W'$, so $k<b$ by (B3). We have $a<k<b$, but Step~3 requires
$a>b$ because $g_a\in D'$ and $g_b\in W'$.

\smallskip\emph{Case C: $i=\ell_k$ and
$g_k\notin P_{\ell_k}(\nu\pass)$.}
\emph{(C1) $W'=\{g_k\}$.} Suppose $w\in W'\setminus\{g_k\}$.
Let $R_{\ell_k}=(g_k,\dots)$ and $R_m=(w,\dots,g_k)$.
For each $j\notin K(\nu)\cup\{m,\ell_k\}$, the nonempty set $W_j(\nu)$
contains an object $w_j\ne g_k$. Indeed, $W_j(\nu)=\{g_k\}$ would mean
that both $j$ and $\ell_k$ lurk $g_k$ at $\nu$, contrary to (P1).
Let $R_j=(w_j,\dots,g_k)$. At this profile $R\in\bS(\nu\pass)$,
$\ell_k$ ranks $g_k$ first and every other unclinched agent ranks $g_k$
last. By Lemma~\ref{lem:pw-tb} at $\nu\pass$, $f_{\ell_k}(R)=g_k$,
contrary to $g_k\notin P_{\ell_k}(\nu\pass)$. Thus $W'\subseteq\{g_k\}$.
Since $W'\ne\varnothing$, $W'=\{g_k\}$.

Thus $m$ lurks $g_k$ at $\nu\pass$, and $D_m(\nu\pass)=D'$.
\emph{(C2) For every $R_{-m}\in S_{-m}(\nu)$, every type of
$S_m(\nu\pass)$ receives $g_k$ at $R_{-m}$.} These types are then
determined on $\bS(\nu\pass)$, contradicting Step~2. To prove (C2), fix
$R_{-m}$. By
(L1) at $\nu\pass$ and the case assumption, $\ell_k$ receives
$x_0:=\topof{R_{\ell_k}}{D_k}$ at $(t,R_{-m})$ for every
$t\in S_m(\nu\pass)$. Let $k_0=k$. Suppose that, for some $q\geq0$, we
have indices $k=k_0<k_1<\dots<k_q$ such that, for every
$t\in S_m(\nu\pass)$ and every $0\leq p\leq q$, the agent $\ell_{k_p}$
receives $x_p:=\topof{R_{\ell_{k_p}}}{D_{k_p}}$ at $(t,R_{-m})$, and
$x_{p-1}=g_{k_p}$ for $1\leq p\leq q$.
\begin{itemize}[nosep]
\item Suppose $x_q\in D'$. By Step~2, the type $(g_k,x_q,\dots)$ of
$m$ receives $g_k$ or $x_q$. Since $\ell_{k_q}$ receives $x_q$,
this type receives $g_k$ at $R_{-m}$. By (L2) at $\nu\pass$, every
type in $S_m(\nu\pass)$ receives $g_k$ at $R_{-m}$. This is (C2).
\item Suppose $x_q\notin D'$. Then $x_q\in D_{k_q}\subseteq U$
by~\eqref{eq:pw-l5}, and $x_q\notin G$ by Step~1. Hence $x_q=g_c$ for some
$c$. Here $c\ne k_q$ because $g_{k_q}\notin D_{k_q}$, and $c<k_q$ is
impossible, because then $g_c\notin D_{k_q}$ by (P4). So $c>k_q$, and we
let $k_{q+1}=c$. For every $t\in S_m(\nu\pass)$, the object $g_c$ is taken by
$\ell_{k_q}$ at $(t,R_{-m})$, so by (L1) the agent $\ell_c$ receives
$x_{q+1}:=\topof{R_{\ell_c}}{D_c}$ there. The hypothesis holds for
$q+1$.
\end{itemize}
Since $k_0<k_1<\dots\leq r$, the case $x_q\in D'$ occurs for some $q$.
\end{proof}

By Proposition~\ref{prop:pw-nobad}, statements (P1)--(P5) of
Lemma~\ref{lem:pw-P} hold at every node of $\cT$.

\subsection{Envy is acyclic}\label{app:pw-acyclic}

\begin{proof}[Proof of Theorem~\ref{thm:osp-pairwise}, deterministic case]
Let $R$ be a profile, with path $\nu_0,\nu_1,\dots$ from the root, and
let $x_a=f_a(R)$.
For each $a\in N$, let $\kappa(x_a)$ be the unique $k$ such that
\[
 m(\nu_k)=a,\qquad \nu_{k+1}=\nu_k[R_a].
\]
Then $x_a=\delta_a(R_a,\bS(\nu_{\kappa(x_a)}))$.
Let $\tau(x)$ be the least
$k$ such that $\nu_{k+1}=\nu_k\pass$ and $m(\nu_k)$ becomes a lurker of
$x$ at $\nu_k$, with $\tau(x)=\infty$ if there is no such $k$. Let
\[
 \varphi(x)=\min\{\kappa(x),\tau(x)\}.
\]

\emph{Claim: if $x_b\succ_{R_a}x_a$, then
$\varphi(x_b)<\varphi(x_a)$.}

(F1) Suppose an agent lurks $z$ at $\nu_k$. That agent became a lurker
of $z$ at some $\nu_j$ with $j<k$. Hence $\tau(z)\leq j<k$.

(F2) Let $x=x_a$ and $h=\nu_{\kappa(x)}$. Suppose $\tau(x)<\infty$.
Let $c=\nu_{\tau(x)}$ and $\ell=m(c)$. At $c\pass$, agent $\ell$ lurks
$x$. Since a pass assigns no object,
\[
 x\in W_\ell(c\pass)\subseteq U(c)=U(c\pass).
\]
Now $c\pass=\nu_{\tau(x)+1}$, and $x\notin U(\nu_k)$ for $k>\kappa(x)$.
Thus $\tau(x)+1\leq\kappa(x)$ and $\varphi(x)=\tau(x)$.
Since $x\in U(h)$, (P3) implies that $\ell$ still lurks $x$ at $h$.
By (P1), no other agent lurks $x$ at $h$. At the pass,
$O_\ell(c\pass)=P_\ell(c)$. By (L3), $O_\ell(h)=O_\ell(c\pass)$.
If nobody lurks $x$ at $h$, then
$\tau(x)=\infty$ and $\varphi(x)=\kappa(x)$.

Let $x=x_a$ and $y=x_b$ with $y\succ_{R_a}x$, and let $h=\nu_{\kappa(x)}$.

\emph{Case 1: nobody lurks $x$ at $h$.} Then $\varphi(x)=\kappa(x)$. By
Lemma~\ref{lem:pw-box}(a), $x=\topof{R_a}{P_a(h)}$, so $y\notin P_a(h)$.
If $y\notin U(h)$, then $b$ clinched $y$ before the path reached $h$.
Thus $\kappa(y)<\kappa(x)$. If $y\in U(h)$, then $y\notin D_a(h)$ by
Lemma~\ref{lem:pw-inv}(iii). By Lemma~\ref{lem:pw-f5}\ref{item:unblocked-possible}, some $j\ne a$
blocks, hence lurks, $y$ at $h$, and $\tau(y)<\kappa(x)$ by (F1).

\emph{Case 2: $a$ lurks $x$ at $h$.} With $c$ as in (F2), $\ell=a$ and
$\varphi(x)=\tau(x)$. As $R_a\in S_a(h)=T(O_a(h),D_a(h))$ and
$W_a(h)=\{x\}$, $x=\topof{R_a}{O_a(h)}$, so
$y\notin O_a(h)=P_a(c)$. If $y\notin U(c)$, then
$\kappa(y)<\tau(x)$. Otherwise, by Lemma~\ref{lem:pw-f5}\ref{item:blocked-pass} at $c$,
some $j\neq a$ lurks $y$ at $c$, and $\tau(y)<\tau(x)$ by (F1).

\emph{Case 3: some $\ell\ne a$ lurks $x$ at $h$.} With $c$ as in (F2),
$\ell=m(c)$ and $\varphi(x)=\tau(x)$. By Lemma~\ref{lem:pw-K} at $h$,
$x\succ_{R_a}u$ for all $u\in D_\ell(h)$. Since $y\succ_{R_a}x$, we have
$y\notin D_\ell(h)$ and $y\ne x$. Hence $y\notin O_\ell(h)=P_\ell(c)$.
If $y\notin U(c)$,
then $\kappa(y)<\tau(x)$. Otherwise, by Lemma~\ref{lem:pw-f5}\ref{item:blocked-pass} at
$c$, some $j\ne\ell$ lurks $y$ at $c$, and $\tau(y)<\tau(x)$ by (F1).

In all three cases, $\varphi(y)<\varphi(x)$, as claimed.
If $\alpha$ is a Pareto improvement on $f(R)$ at $R$, let
$A=\{i:\alpha(i)\ne x_i\}$. Since allocations are bijections,
$\alpha$ permutes the objects $\{x_i:i\in A\}$ among the agents in
$A$. A nontrivial cycle $i_1,\ldots,i_k$ of this permutation satisfies
$\alpha(i_s)=x_{i_{s+1}}\succ_{R_{i_s}}x_{i_s}$, with $i_{k+1}=i_1$.
By the claim, we obtain the contradiction
\[
 \varphi(x_{i_1})>\varphi(x_{i_2})>\cdots>
 \varphi(x_{i_k})>\varphi(x_{i_1}).
\]
\end{proof}

\end{document}